\documentclass[aps,prl,reprint,longbibliography,nofootinbib,superscriptaddress]{revtex4-2}
\usepackage[T1]{fontenc}
\usepackage{amsmath,amssymb,bm,graphicx,xcolor,enumitem}
\usepackage{xcolor}
\definecolor{apsblue}{RGB}{46, 48, 146}
\usepackage[colorlinks=true,
  linkcolor=apsblue,
  citecolor=apsblue,
  urlcolor=apsblue]{hyperref}
\usepackage{array}[=2016-10-06]

\newcommand{\aem}{\alpha_{\mathrm{EM}}}
\newcommand{\Anomaly}{\mathcal{A}_E}
\newcommand{\RM}{\mathrm{RM}}

\begin{document}
\title{Axion Strings from Strong-Lens Polarimetry}
\author{Sai Charan Chandrasekar}
\email[E-mail:]{sai.sekar@okstate.edu}
\affiliation{Department of Physics, Oklahoma State University, Stillwater, Oklahoma, USA}
\author{Stefano Profumo}
\email[E-mail:]{profumo@ucsc.edu}
\affiliation{Department of Physics and Santa Cruz Institute for Particle Physics, University of California, Santa Cruz, California, USA}

\begin{abstract}
A photon loop formed by strongly lensed images can link a cosmic axion
string and acquire an achromatic polarization difference set by the
electromagnetic anomaly of the axion. We show that a static differential
offset exactly mimics this signal in a double, while a quad can test the
restricted image patterns of a locally straight string. Even in a quad,
a single anomalous image can mimic a string. We develop a broadband
Stokes analysis and a survey test for a common rotation quantum.
For CLASS B$1608+656$, conditional on a crossing, our forecast at
$1008$~h on source gives $50\%$ detection efficiency at anomaly coefficient $1.18$
for an ordered 1-pc polarized region, rising to $23.3$ for a strongly
tangled region of the same width. In the most sensitive of three
$10^{5}$-h survey designs at anomaly coefficient $2.49$, $50\%$ power
requires a benchmark string density of about $7700$ Hubble lengths
per Hubble volume. The results quantify how polarized source structure and
rare string crossings limit the reach of lens surveys.
\end{abstract}
\maketitle
\makeatletter
\addtocontents{toc}{\string\tocdepth@munge}
\makeatother

\paragraph{Introduction.}
Two images of a strongly lensed polarized source provide distinct paths
between the same source and observer. If the loop they form links an
axion string, the axion field winds and the two images acquire an
achromatic relative polarization rotation \cite{Agrawal:2019lkr}.
This offers a probe of surviving strings of ultralight axions with
$m_a\sim H_0\simeq 1.4\times10^{-33}\,\mathrm{eV}$, where $H_0$ is the
present Hubble rate in natural units
\cite{Arvanitaki:2009fg,Agrawal:2019lkr,Planck:2018cosmo}. A resolved step
of known winding measures the magnitude of the electromagnetic anomaly
independently of the axion decay constant. This coefficient encodes
the electric charges of the particles that generate it and can test
charge quantization in the underlying theory
\cite{Agrawal:2019lkr,Choi:2023pdp}. Rotation power spectra of the cosmic
microwave background (CMB) constrain a combination of the squared
anomaly and string density for a specified network
\cite{Yin:2021kmx,Jain:2022jrp}.

The difficulty is identifying a measured step. Differential magnification
of unresolved polarized components can change an image's net polarization
angle. Intrinsic variability sampled at unequal emission times and
imperfect removal of Faraday rotation can also leave differential offsets.
We establish what the image geometry can test, use CLASS B$1152+199$ to
benchmark the double-lens estimator, and forecast the single-target and
survey reach using CLASS B$1608+656$ as a quad case study. Smooth axion
dark matter, the target of earlier lens-polarimetry searches
\cite{Basu:2021,Deshmukh:2026}, produces an endpoint signal. At one
observing time the common observer term cancels and unequal delays sample
the source field at different phases. The
\hyperref[supp:sec:axionbg]{Supplemental Material}~\cite{SupplementalMaterial} evaluates this
time-dependent background and the cadence alias for the quad lens that can make it
appear static.

\begin{figure}[t]
\centering
\includegraphics[width=\columnwidth]{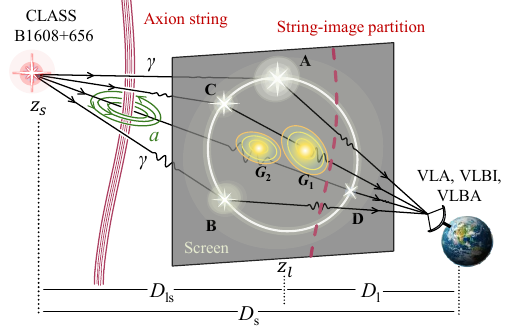}
\caption{A string crossing the ray bundle of the quadruply imaged radio
source CLASS B$1608+656$ ($z_s=1.394$). The two lens galaxies $G_1$ and
$G_2$ lie at $z_l=0.6304$ \cite{Myers:1995,Fassnacht:1996}. The dashed
curve marks the projected partition $\{A,B,C\}\mid\{D\}$ ($w=0001$).
A ray pair on opposite sides encloses one winding, yielding a relative
rotation of magnitude $q$. The string can lie away from the deflector
plane.}
\label{fig:schematic}
\end{figure}

\paragraph{Polarization observable.}
Let $a$ have period $2\pi f_a$ and a photon coupling
$-(g_{a\gamma}/4)aF_{\mu\nu}\widetilde F^{\mu\nu}$, where
$g_{a\gamma}=\aem\Anomaly/(2\pi f_a)$. For a closed pair of paths linking
the string, the differential rotation is $(g_{a\gamma}/2)\oint da$
\cite{Agrawal:2019lkr}. For a single locally straight string whose
projected partition is static during the campaign, this gives
\begin{equation}
q=\frac{\aem}{2}|\Anomaly|,\qquad
\Delta\Theta_{ij}^{\mathrm{str}}=s(w_i-w_j)q .
\label{eq:signal}
\end{equation}
Here $w_i\in\{0,1\}$ labels the side of the string for ray $i$ in the
crossing plane (Fig.~\ref{fig:schematic}), and $s=\pm1$ absorbs the
orientation and sign of the anomaly. Thus $q\simeq0.209^\circ|\Anomaly|$.
The angles are defined modulo $\pi$, and a common rotation is absorbed
into the source angle. The \hyperref[supp:sec:intro]{Supplemental Material} details the theoretical background, the signal and the setup. 

We fit $P=Q+iU$ so that weakly polarized images can be modeled directly
with their measured Stokes covariance. A channel-center expression for
image $i$, epoch $e$, and channel $c$ is
\begin{equation}
\begin{split}
P_{iec}={}&e^{2i(sw_iq+b_i)}\sum_k M_{iekc}D_{iekc}\\
 &\times P_{\mathrm{src},k}(\nu_c,\tau_{ie})\,e^{2i\RM_{iek}\lambda_c^2}.
\end{split}
\label{eq:stokes}
\end{equation}
The polarized components $k$ share a source model evaluated at delayed
emission times $\tau_{ie}=(t_e-\Delta t_i)/(1+z_s)$, where $\Delta t_i$ is the
observed delay relative to a reference image. The weights $M_{iekc}$ describe differential
magnification, $D_{iekc}$ describes depolarization, and $b_i$ is a
static achromatic offset. The likelihood uses the channel response and
allows for session-dependent Faraday screens and additional Faraday
components where supported by the spectra \cite{Burn:1966}. The angle
of a sum of components at different Faraday depths need not be linear
in $\lambda^2$. Residual leakage of Stokes $I$ into $Q$ and $U$ can
produce image-dependent angle offsets even when a common calibration
rotation cancels \cite{NRAO:VLApol,NRAO:VLAcal}. The forecasts assume this
differential leakage is small at the required angle precision. The survey
stress test below illustrates the effect of a persistent offset. The
\hyperref[supp:sec:nuis]{Supplemental Material} details the nuisance model.

\paragraph{What doubles and quads test.}
In a threaded double, Eq.~(\ref{eq:stokes}) contains the same phase for
any decomposition of its intrinsic angle contrast into
$sq+b_i-b_j$. Greater precision measures this sum more accurately.
We use published CLASS B$1152+199$ polarimetry to check the differential
estimator. A rotation injected in both components of one image is
recovered by the contrasts between corresponding components, whereas
subtracting those contrasts cancels the common rotation. For the axial
density $p(\Theta)\propto\exp[\kappa\cos 2(\Theta-\mu)]$, the
small-error conversion is $\kappa\simeq1/(4\sigma_\Theta^2)$ for an
angular standard deviation $\sigma_\Theta$ in radians. The six-epoch
reanalysis, with the angle--rotation-measure covariance propagated,
gives a net contrast of $+1.92^\circ$ with a $95\%$ interval
$[-8.73^\circ,+10.08^\circ]$. The interval concerns the total differential
rotation. The estimator and its coverage tests are detailed in the \hyperref[supp:sec:doublefaraday]{Supplemental Material}.

A quad supplies three independent contrasts. In the small-angle regime,
let $\bm d=(\Theta_{0,A}-\Theta_{0,B},\Theta_{0,C}-\Theta_{0,B},
\Theta_{0,D}-\Theta_{0,B})$ be the zero-wavelength angles relative to
image $B$, with their full covariance. A fixed partition in the absence of offsets predicts
$sq\bm v_w$, where $\bm v_w=(w_A-w_B,w_C-w_B,w_D-w_B)$.
We compare a zero-step model, a model on an admissible template,
and a model with three free contrasts. The first comparison tests for a
step, and comparison with free contrasts tests compatibility with the
template. For four rays in convex position a straight line admits six
of the seven nontrivial unordered partitions. Four isolate a single
image and two separate adjacent pairs. The diagonal pairing is
forbidden. For isotropic, uniformly located lines, the probability of
each cut conditional on a crossing is its share of the measure of
lines intersecting the image hull \cite{Santalo:1976}.
The \hyperref[supp:sec:quant]{Supplemental Material} details these weights and the pattern tests.

Unrestricted image-specific offsets can reproduce any template. In particular, one anomalous
image exactly mimics a singleton cut. Requiring two images on each
side rejects such isolated offsets in the noiseless limit, at the
cost of genuine singleton crossings. With noise, pattern recovery and
step detection have different efficiencies. A common $q$ across targets
provides a further test under the hypothesis of one axion species.

\begin{figure}[t]
\centering
\includegraphics[width=\columnwidth]{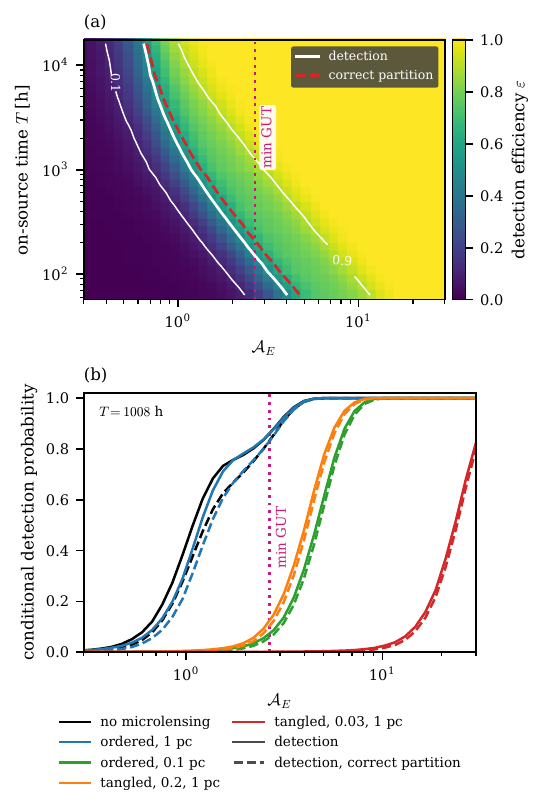}
\caption{Forecast for CLASS B$1608+656$ conditional on one crossing,
at nominal false-alarm probability $1.35\times10^{-3}$ after the
single-system search. (a) Detection efficiency versus anomaly magnitude
and on-source time for an ordered region of width $1$~pc. White contours
mark efficiencies of $0.1$, $0.5$, and $0.9$. The red dashed contour
marks $50\%$ probability of detection with the correct partition.
(b) Both probabilities at $1008$~h for five source models. The tangled
models are labeled by the ratio of observed to local polarized fraction.
The line labeled ``min GUT'' denotes the GUT-motivated benchmark $|\Anomaly|=8/3$
\cite{Agrawal:2017cmd}.}
\label{fig:single}
\end{figure}

\paragraph{Single-quad forecast.}
The CLASS B$1608+656$ forecast uses published radio fluxes and delays
\cite{Fassnacht:2002} and available polarimetry \cite{Mitra:2012}, with
$21$ epochs of $X$, $Ku$, and $K$ observations over $4.4$~yr. The
polarized fraction of the faint image $D$ is unmeasured and must be
modeled. In particular, the reported radio astrometric precision
\cite{Spingola:2020} does not determine the size of the polarized emission
region. We explore source models by weighting spatially varying Stokes
maps with image-specific magnification maps. A uniform polarization
angle is invariant under scalar magnification, but differential weighting
of components with different angles can change the net angle.

In the Faraday injection tests, session screens and a selected second
component give nearly unit rms pulls for the validated structures.
More complex screens can fail the goodness-of-fit cut. The forecasts
apply where the fit acceptance is high. The \hyperref[supp:sec:quad]{Supplemental Material} gives
the acceptance, coverage, and the dependence on within-epoch
Faraday structure for the quad lens.

Figure~\ref{fig:single} shows the probability of detecting a string
conditional on a crossing, with the threshold set after scanning
winding patterns, signs, and amplitudes. At $1008$~h on source,
the anomaly magnitude yielding $50\%$ detection efficiency is $1.18$
for an ordered polarized region of 1-pc Gaussian width, $4.61$ for
an ordered $0.1$-pc region, and $23.3$ for a strongly tangled 1-pc
region. For the ordered 1-pc model, $|\Anomaly|=8/3$ reaches $50\%$ detection
efficiency at about $149$~h, and at $1008$~h the threshold for $50\%$
probability of detecting and correctly identifying the partition is $1.33$.
The partition isolating image $D$ is the least precisely measured.
Resolved broadband polarimetry of all four images, especially $D$, and
VLBI constraints on the polarized source structure would reduce the main
forecast uncertainties. Table~\ref{supp:tab:followup} of the \hyperref[supp:sec:followup]{Supplemental Material} summarizes the observations needed for candidate quads.

\paragraph{Survey power.}
For an untagged population of lenses, let $p_j(\xi)$ be the crossing
probability of target $j$ and $\eta$ describe the nuisance population.
We use the likelihood
\begin{equation}
\mathcal L=\prod_j \left[(1-p_j)f_{0j}(\bm d_j|\eta)
                     +p_j f_{1j}(\bm d_j|q,\eta)\right],
\label{eq:mixture}
\end{equation}
where $f_{0j}$ and $f_{1j}$ describe unthreaded and threaded data.
The latter averages over admissible cuts and both signs. The nuisance model includes per-image
scatter and an anomalous-image population. Every survey target enters
the likelihood. Candidate counts diagnose the fit, and the discovery
statistic compares the profiled likelihood with its value at $\xi=0$.

We extend the approximate cosmological double-lens normalization of
Ref.~\cite{Agrawal:2019lkr} to multi-image bundles by replacing the
two-image separation with $\beta_{\mathrm{eff}}$, half the perimeter
of the image hull. In the benchmark the projected geometry is scaled
from a single-plane lens. By the Cauchy--Crofton formula, this
replacement preserves the relative measure of separating lines
\cite{Santalo:1976}. We adopt
\begin{equation}
p_j(\xi)\simeq10^{-3}
      \left(\frac{\xi}{100}\right)
      \left(\frac{\beta_{\mathrm{eff},j}}{10''}\right),
\label{eq:crossing}
\end{equation}
where $\xi$ is the string length per Hubble volume in Hubble units.
The survey cross-quad geometry has $\beta_{\mathrm{eff}}=1.697''$ and
$p_j=1.697\times10^{-6}\xi$. The crossing normalization affects
the inferred density and leaves the conditional forecast unaffected.
At $\xi=100$, even $1600$ such targets have only a $24\%$ chance of
including any crossing, assuming independent targets.

\begin{figure}[t]
\centering
\includegraphics[width=\columnwidth]{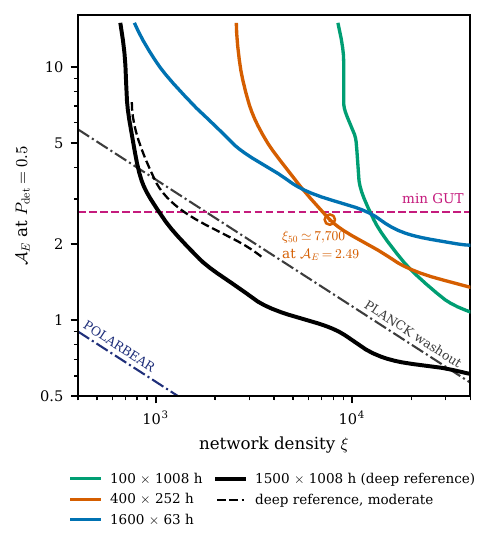}
\caption{Forecast anomaly magnitude for $50\%$ survey detection power
versus density $\xi$, at nominal global false-alarm probability
$1.35\times10^{-3}$. Solid curves use the clean nuisance population.
The black dashed curve uses the moderate population for the deep
reference. Gray and blue dash-dotted curves show model-dependent CMB
comparisons from Planck polarization washout and a stable-loop fit
to POLARBEAR data, respectively
\cite{Agrawal:2019lkr,Fedderke:2019ajk,Jain:2022jrp}. The horizontal
dashed line marks the benchmark $|\Anomaly|=8/3$.}
\label{fig:survey}
\end{figure}

We compare three allocations of approximately $10^5$~h on source
and a deeper reference of $1.51\times10^6$~h. These are simulated
populations with B1608-like noise and an ordered 1-pc polarized region,
with a spread in polarized flux across targets. The detection threshold is calibrated after the search over $q$ and
$\xi$, using $75{,}000$ null surveys per calibration population and
$100{,}000$ independent null surveys per validation population. The
moderate per-image nuisance population yields validated false-alarm
probabilities of $(1.17$--$1.48)\times10^{-3}$ across the four designs.
A shared $0.05^\circ$ rms offset of image $D$ across all targets raises
the deep reference's false-alarm probability to $2.92\times10^{-3}$.
The deep forecast therefore depends on control or explicit modeling
of shared calibration errors.

For $|\Anomaly|=2.49$, the $400\times252$~h design requires
$\xi\simeq7700$ for $50\%$ power in the clean population, with a
$68\%$ Monte Carlo interval of $7600$--$7800$ (Fig.~\ref{fig:survey}).
The deep reference reaches $\xi\simeq1100$ at the same anomaly
magnitude. Allocating the fixed budget to more targets works better
at larger $q$, where the number of crossings becomes limiting.
Extrapolations of global-string simulations motivate benchmark
densities of  $\mathcal{O}(10-100)$
\cite{Agrawal:2019lkr,Gorghetto:2020qws,Benabou:2024msj,Saikawa:2024bta}. The high
densities at which the surveys gain power are part of an exploratory
scan, $1\lesssim\xi\lesssim3\times10^4$.
The CMB comparisons in Fig.~\ref{fig:survey} depend on the assumed
radiation spectrum or loop population and are external to the lens
likelihood. The POLARBEAR comparison identifies the stable-network
length parameter $\xi_0$ with the benchmark $\xi$. Under that mapping,
the comparison lies below the survey's $50\%$ contours throughout
the displayed density range. SPTpol gives a tighter constraint in the same analysis \cite{Jain:2022jrp}.

\paragraph{Conclusion.}
A straight axion string predicts a restricted set of polarization steps
in a quad. The geometry can rule out a string interpretation for some
achromatic patterns, while an anomalous image remains degenerate with a
singleton crossing. A survey can test a common rotation quantum across
many targets, with sensitivity governed by the faint images, polarized
source structure, density of strings, and shared calibration. At the
lower densities motivated by network simulations, the rarity of crossings
limits the benchmark surveys even if the conditional measurement of a
threaded system is precise. 

\begin{acknowledgments}
\paragraph{Acknowledgments.} We thank the organizers and the local committee at the University of
Oklahoma for their hospitality at the SUSY 2026 summer school and
conference, where this work began. S.C.C. was supported in part by the
U.S. Department of Energy under Grant No.~DE-SC0016013.
S.P. acknowledges partial support from the U.S.\ Department of Energy
grant number DE-SC0010107. Some computations
were performed with SLURM~\cite{Yoo:2003slurm} at the High Performance Computing Center at Oklahoma
State University, supported in part by the National Science Foundation
under Grant No.~OAC-1531128. For the computations and simulations we
used NumPy~\cite{Harris:2020numpy}, SciPy~\cite{Virtanen:2020scipy},
Astropy~\cite{Astropy:2013,Astropy:2018,Astropy:2022} with the Planck 2018
cosmology~\cite{Planck:2018cosmo}, Matplotlib~\cite{Hunter:2007matplotlib},
pandas~\cite{McKinney:2010pandas,pandas:zenodo}, Numba~\cite{Lam:2015numba},
and emcee~\cite{ForemanMackey:2013emcee}.
\end{acknowledgments}

\paragraph{Data Availability.}
The observational inputs are from the publications cited in the
Supplemental Material. The analysis code, simulation configurations,
and cached results underlying Figs.~\ref{fig:single} and \ref{fig:survey}
will be released in the GitHub repository and the Zenodo deposit in Ref.~\cite{Chandrasekar:2026gravlensax},
for which a DOI has been reserved.

\paragraph{AI Use Disclosure.}
OpenAI Codex (GPT-6.2 Sol) and Anthropic Claude Code (Opus 5.5) assisted with manuscript editing
and restructuring, reference checks, and simulation optimization for
high-performance computing. The authors reviewed the text and references, checked the
forecasts against their simulation outputs, and take responsibility for
the work.

\bibliography{references}

\clearpage
\onecolumngrid
\makeatletter
\def\set@footnotewidth{\hsize\textwidth\linewidth\hsize}
\let\compose@footnotes\compose@footnotes@one             
\onecolumn@grid@setup                                      
\makeatother

\setcounter{secnumdepth}{3}
\setcounter{section}{0}
\setcounter{equation}{0}
\setcounter{figure}{0}
\setcounter{table}{0}
\renewcommand{\theequation}{S\arabic{equation}}
\renewcommand{\thefigure}{S\arabic{figure}}
\renewcommand{\thetable}{S\arabic{table}}
\renewcommand{\theHequation}{supp.\arabic{equation}}
\renewcommand{\theHfigure}{supp.\arabic{figure}}
\renewcommand{\theHtable}{supp.\arabic{table}}

\section*{Supplemental Material for ``Axion Strings from Strong-Lens Polarimetry''}
\begin{center}
Sai Charan Chandrasekar and Stefano Profumo
\end{center}
\makeatletter
\addtocontents{toc}{\string\tocdepth@restore}
\makeatother

\noindent This supplemental material provides additional theoretical background and methodology that went into the CLASS B1152+199 and CLASS B1608+656 analyses. Section~\ref{supp:sec:intro} describes the axion-string signal, its theoretical motivation, the
crossing probability of the lens setup and the operating point of this analysis. Section~\ref{supp:sec:nuis} gives the forward model and
nuisance treatment uniformly formulated for both lenses. Section~\ref{supp:sec:double} presents the estimator benchmark
for CLASS B$1152+199$. Section~\ref{supp:sec:quant} develops the geometric and
population statistical tests, and Sec.~\ref{supp:sec:quad} gives the CLASS B$1608+656$
forecast, survey power, and Sec.~\ref{supp:sec:followup} gives source-by-source follow-up requirements for already detected quad systems.

\section{Axion strings threading a gravitational lens: Theoretical Background}
\label{supp:sec:intro}

\subsection{Ultralight axion strings, the UV anomaly and the topological phase}
\label{supp:sec:signal}

An axion is the compact phase of a field with a spontaneously broken
global $U(1)$ symmetry. When the symmetry breaks after inflation,
strings can form by the Kibble mechanism
\cite{Kibble:1976sj,Vilenkin:1982ks,Sikivie:1982qv,Agrawal:2019lkr}.
Around a unit string the field $a$ changes by one period, $2\pi f_a$.
The mass range of interest here, $m_a\sim H_0$, is motivated by the
string axiverse \cite{Svrcek:2006yi,Arvanitaki:2009fg,Demirtas:2018akl}.
When the Hubble rate falls below the axion mass, domain walls can form.
The subsequent survival of the network depends on the domain-wall number
and on any bias between vacua \cite{Agrawal:2019lkr}.

The photon coupling $g_{a\gamma}=\aem\mathcal{A}_E/(2\pi f_a)$ in the
Letter uses the convention $|\mathcal{A}_E|=2|\mathcal{A}|$ relative to
Ref.~\cite{Agrawal:2019lkr}. The mixed electromagnetic anomaly weights
the squared electric charges of the contributing fermions by their
Peccei--Quinn charges. The test of charge quantization therefore depends
on the Peccei--Quinn normalization and on the field content
\cite{Agrawal:2019lkr,Choi:2023pdp}. The value $|\mathcal{A}_E|=8/3$
($0.557^{\circ}$ per winding) shown in the Letter is a
GUT-motivated benchmark \cite{Agrawal:2017cmd}.

To leading order in $g_{a\gamma}$ the birefringence accumulated along a
ray from emission to observation is a total derivative
\cite{Carroll:1989vb,Harari:1992ea},
\begin{equation}
\delta\Theta = \frac{g_{a\gamma}}{2}
\left[a(x_{\mathrm{obs}})-a(x_{\mathrm{em}})\right].
\end{equation}
For two rays with common endpoints, continuing $a$ along the closed
path gives $\oint da=2\pi f_a n$, where $n$ is the linking number.
The resulting relative rotation is an achromatic geometric phase
\cite{Agrawal:2019lkr,Pancharatnam1956Generalized,Aharonov1959},
\begin{equation}
\Delta\Theta_{\mathrm{topo}}=\frac{g_{a\gamma}}{2}\oint da
=n\,\frac{\aem}{2}\mathcal{A}_E .
\label{supp:eq:topo}
\end{equation}
The factors of $f_a$ cancel. Even if domain walls localize the changes
in $a$, the full winding of a surviving linked string gives the same
phase \cite{Agrawal:2019lkr}. In the forecasts a threaded system
contains one crossing, with rotation magnitude
\begin{equation}
q=\frac{\aem}{2}|\mathcal{A}_E| .
\label{supp:eq:q}
\end{equation}

\subsection{The observable and geometry of the setup}
\label{supp:sec:observable}
Strongly-lensed gravitational systems naturally offer such geometric phase measurement experimental setups (Fig.~\ref{fig:schematic} of the Letter). Light from one source reaches the observer along
two or more paths, which are seen as distinct images. If a string passes between the paths, the images of the same source carry
different polarization angles. We denote the intrinsic polarization angle of image $i$ by $\Theta_{0,i}$, the angle extrapolated to zero wavelength (Sec.~\ref{supp:sec:N}).
As in the Letter, $w_i$ labels the side of the string and the \emph{sense} $s=\pm1$ absorbs
the orientation and sign of the anomalous rotation on either side of the string. The image contrasts are
\begin{equation}
\Delta\Theta_{ij} \equiv \Theta_{0,i} - \Theta_{0,j} = s\left(w_{i} - w_{j}\right)q + b_{i} - b_{j} + \epsilon_{ij},
\label{supp:eq:obs}
\end{equation}
because the intrinsic angle of the source and the absolute calibration of the instrument are common to all images.
Here,  $b_{i}$ collects the achromatic nuisance offsets of image $i$ which we introduce in Sec.~\ref{supp:sec:nuis} and $\epsilon_{ij}$ is a standard
noise factor between a pair of images.

Across a lens bundle smaller than the projected curvature scale of straight strings or string loops,
a string segment can be approximated by a line. This divides the rays into two groups denoted by $w_{i}\in\left\{0, 1\right\}$. A system of $n_{\mathrm{img}}$ images has
$n_{\mathrm{img}} - 1$ independent contrasts and, without nuisances, we have two unknowns, the common angle and $q$. Each admissible assignment $\{w_{i}\}$ of winding labels is a \emph{winding pattern} $k$. With a reference image $r$, the
$n_{\mathrm{img}}-1$ contrasts $d_{i} = \Delta\Theta_{ir}$ form a vector $d = q\,T_{k} + b + \epsilon$, where the \emph{template}
$T_{k,i} = (w_{i} - w_{r})$, takes the values $0$ and $\pm 1$. every other pairwise difference is a linear combination of
these, and the contrasts share the noise of image $r$. A
doubly imaged system therefore measures a single number, $\Delta\Theta = s q + b_{A} - b_{B}$, and cannot separate a
topological rotation from an achromatic offset of any other origin. Sec.~\ref{supp:sec:double} demonstrates this
degeneracy on real data. With three or more images, the pattern of rotations over the images is constrained by
geometry, and the amplitude must be the same quantum in every threaded system. We see that the observable, although of the geometric phase type, sheds light on the fundamental charge quantization and thus resembles the results of the Millikan oil drop experiment~\cite{Millikan1913}. 

We now calculate the probability of a threaded system occurring in nature. The length of strings per unit proper volume is $\xi H^{2}$, and the probability that a string pierces the surface
spanned by two light paths is the product of this density and the area between the paths. For two images separated
by the angle $\beta$,  Ref.~\cite{Agrawal:2019lkr} gives us the probability of a string piercing a lensed system
\begin{subequations}
\begin{align}
    p &\simeq \xi\,A_{\mathrm{enc}}H_{0}^{2}, \qquad A_{\mathrm{enc}} = \frac{D_{l}D_{s}\,\beta}{2} \label{supp:eq:pleft} \\ 
    p(\xi,\beta)&\approx 10^{-3}\left(\frac{\xi}{100}\right)\left(\frac{\beta}{10''}\right), \label{supp:eq:pright}
\end{align}    
\end{subequations}
with $D_{l}$ and $D_{s}$ the angular-diameter distances of lens and source. For three or more images, a string
threads the system whenever its projection separates at least one image from the others, i.e. whenever the line
crosses the convex hull of the image positions. By the Cauchy--Crofton formula, the measure of lines that meet a convex
set equals its perimeter~\cite{Santalo:1976} and a segment of length $\beta$ has perimeter $2\beta$. A system of several
images therefore enters Eq.~(\ref{supp:eq:pright}) with
\begin{equation}
\beta_{\mathrm{eff}} = \tfrac{1}{2}\times\left(\text{perimeter of the convex hull of the images}\right),
\label{supp:eq:betaeff}
\end{equation}
which reduces to $\beta$ for a pair. Every probability, expected count and survey reach in this work uses Eq.~(\ref{supp:eq:pright}) with Eq.~(\ref{supp:eq:betaeff}): $\beta = 1.56''$ for CLASS~B$1152+199$, $\beta_{\mathrm{eff}} =
3.034''$ for CLASS~B$1608+656$ alone, and $\beta_{\mathrm{eff}} = 1.697''$ for the survey quads of Sec.~\ref{supp:sec:quad},
which are cross-shaped with a largest separation of $1.2''$ for which, $p(\xi,\beta_{\mathrm{eff}}) = 1.697\times10^{-6}\,\xi$. Two system-specific evaluations bracket this normalization: Eq.~(\ref{supp:eq:pleft}) with each
system's distances gives $0.25$ (CLASS~B$1152+199$) and $0.32$ (CLASS~B$1608+656$ and the survey quads) of the adopted value,
and the integral of the string density over the proper area between the rays (the proper probability of the string threaded lens system taking into account, the redshifts of the sources and lenses),
\begin{equation}
p_{z}(\xi,\beta) = \xi\int_{0}^{z_s}\left[\frac{H(z)}{c}\right]^{2} \,\frac{c\,w(z)\,dz}{(1+z)H(z)},\quad w(z) =\begin{cases}
& \beta\,\chi_{c}(z)/(1+z), \quad z\le z_l\\
&\beta\,\chi_l\left[\chi_s - \chi_{c}(z)\right]/
\left[\left(\chi_s - \chi_l\right)(1+z)\right],  \quad z_{l}<z\le z_{s}
\end{cases} 
\label{supp:eq:pH}
\end{equation}
gives $0.59$ and $0.99$ respectively. Here, $w(z)$ is the proper separation of the light rays and $\chi_{c}$, the
comoving distance. The spread reflects the redshifts of each system, which Eq. (\ref{supp:eq:pright}) does not resolve; it affects no conditional result. All survey results below use Eq. (\ref{supp:eq:pright}) with $\beta_{\mathrm{eff}} = 1.697''$, which for the redshifts of B$1608+656$ agrees with Eq. (\ref{supp:eq:pH}) to $1\%$. A survey of real quads must instead use Eq. (\ref{supp:eq:pH}) averaged over the redshift distribution of its targets. Because the detection power depends on $p$ only through $p\,\xi$ and every $\xi_{50}$ quoted below then scales as $p/\langle p_{z}\rangle$. A target crossed by two strings is neglected since the fraction of already threaded targets with a second crossing is $\frac{p^2/2}{p}=p/2$, which for the survey quads is $0.8\%$ at $\xi = 10^{4}$ and $2.5\%$ at $\xi = 3\times10^{4}$, the largest density considered.

\subsection{Limits, reach and the operating point of the statistics}
\label{supp:sec:radiation}

A string network radiates axions, and the ambient field so produced rotates and washes out the polarization of the CMB. The Planck washout bound of Ref.~\cite{Fedderke:2019ajk}, reads $\left(\mathcal{A}_E\aem/2\pi\right)\left\langle a^{2}/f_{a}^{2}
\right\rangle^{1/2}\le0.15$, and the network radiates roughly $\left\langle a^{2}/f_{a}^{2}\right\rangle \simeq\xi\ln\left(m_{r}/H\right)/100$
~\cite{Agrawal:2019lkr}, which for $\ln\left(m_{r}/H_{0}\right) = 129$, gives $\xi\mathcal{A}_E^{2}\le
1.28\times10^{4}$. The washout bound thus reads as
\begin{equation}
|\mathcal{A}_{E}| \lesssim 113\,\xi^{-1/2} .
\label{supp:eq:rad}
\end{equation}
Eq.~(\ref{supp:eq:rad}) depends on the radiation spectrum of the network and on the CMB analysis, neither of which a lensing
measurement tests. It is shown as an external model-dependent overlay in Fig.~\ref{fig:survey} of the Letter.
The discovery statistic, its threshold, and detection power are computed
without imposing this as an apriori bound. A second comparison in Fig.~\ref{fig:survey} of
the Letter uses the $95\%$ C. L stable-string bound $\mathcal A^2\xi_0<81$
from the POLARBEAR data fit of Ref.~\cite{Jain:2022jrp}, Table~3.
Identifying the scaling-network string length parameter $\xi_0$ with our
benchmark $\xi$ and using $|\mathcal A_E|=2|\mathcal A|$ gives
\begin{equation}\label{eq:POLARBEAR}
    |\mathcal A_E|<18\,\xi^{-1/2}.
\end{equation} 
This result depends on the adopted loop population. CMB rotation power-spectrum measurements also constrain the
combined amplitude at fixed network shape, i.e. $\mathcal{A}_E^2\xi$~\cite{Yin:2021kmx,Jain:2022jrp}. Given these model-dependent bounds from CMB measurements, our complementary measurements from strong lensing require the following three kinds of statements for conclusively bounding $\mathcal{A}_E$ with a single lens and a collection of lenses:

\paragraph{Detection.} A detection is claimed when a test statistic exceeds a threshold fixed by its distribution in the
absence of strings. We use one operating point throughout, a \emph{false-alarm probability} of $1.35\times10^{-3}$, the
one-sided tail of a Gaussian beyond $3\sigma$. For one system, this is evaluated after the search over winding patterns and
sense of the winding and quantum. For a survey, after the search over quantum and network density, so that it is a global
$3\sigma$ (Sec.~\ref{supp:sec:quadsurvey}). The \emph{detection efficiency} $\varepsilon$ is the probability that a threaded system
exceeds this threshold, and $\mathcal{A}_{E,50}$ is the value at which $\varepsilon = 0.5$, i.e.\ at which the median
observation is a $3\sigma$ detection. For a survey, the \emph{detection power} $P_{\mathrm{det}}(\mathcal{A}_{E},\xi)$ is the
probability that the survey exceeds the global threshold. It includes every target and every source of false candidates.
A one-sided $5\sigma$ criterion ($2.87\times10^{-7}$) requires a null tail that the Monte Carlo banks do not resolve and is
not used. Every forecast states its observing budget, with $T$ the on-source time per target in hours h.

\paragraph{Limits from a measurement.} When a measured system yields a distribution of $\Delta\Theta$ (Sec.~\ref{supp:sec:double}),
we quote the magnitude limit $U_{95}$, defined by $P\left(\left|\Delta\Theta\right| \le U_{95}\right) = 0.95$. Because
Eq.~(\ref{supp:eq:obs}) contains the achromatic offsets $b_{i}$, a limit on the rotation becomes a limit on the anomaly ratio only
if a string threads the system ($|n| = 1$, conditional) and the offsets are bounded, $|b| \le b_{\max}$:
\begin{equation}
\left|\mathcal{A}_{E}\right| \le \frac{U_{95} + b_{\max}}{\alpha_{\mathrm{EM}}/2},
\label{supp:eq:enbound}
\end{equation}
and $b_{\max}$ is always stated\footnote{The $97.5^{\mathrm{th}}$ percentile of the signed distribution used in
Refs.~\cite{Basu:2021,Deshmukh:2026} is not in general a $95\%$ bound on $|\Delta\Theta|$. We quote it only in reproducing those
analyses.}.

\paragraph{Forecast reach.} For a system not yet observed, with forecast error $\sigma_{k}$ on the amplitude of pattern $k$
(Sec.~\ref{supp:sec:quad}), the conditional reach is
\begin{equation}
\mathcal{A}_{E,95} = \frac{1.96\,\max_{k}\sigma_{k}}{\alpha_{\mathrm{EM}}/2},
\label{supp:eq:en95}
\end{equation}
with the maximum over admissible patterns because the pattern is not known in advance. Its limit for infinite integration time,
set by static achromatic offsets alone, is the \emph{per-system floor}. We now establish the common lens models and nuisance ladders that will be applied to the double and quad lenses alike.

\section{Lens modeling and methodology}
\label{supp:sec:nuis}

Linear polarization is described by $P = Q + iU = |P|\,e^{2i\Theta}$, with $Q$ and $U$ the Stokes parameters. For image $i$, epoch
$e$ at time $t_{e}$ and channel $c$ at wavelength $\lambda_{c}$, the common model to every lens system is
\begin{equation}
P_{iec} = \mu_{i}\sum_{k} w_{ik}\,S_{k}\,p_{k}\,
e^{2i\left[\Theta_{k} + \Theta_{\mathrm{src}}\left(\tau_{ie}\right)\right]} \times e^{2i\left[\left(\mathrm{RM}_{i} + \delta\mathrm{RM}_{ie}\right)\lambda_{c}^{2} + sw_{i}q + b_{i}\right]}\,
e^{-2\sigma_{\mathrm{RM},i}^{2}\lambda_{c}^{4}}\,D_{ic} .
\label{supp:eq:forward}
\end{equation}
Here, the sum runs over the emission components $k$ of the source, with flux density $S_{k}$, fractional polarization $p_{k}$ and angle
$\Theta_{k}$; $\mu_{i}$ is the magnification of the image and $w_{ik}$ the weight that microlensing gives component $k$ in image $i$;
$\Theta_{\mathrm{src}}$ is the time-variable part of the source angle at the emission time $\tau_{ie} = \left(t_{e} - \Delta t_{i}\right)/
\left(1+z_{s}\right)$, with $\Delta t_{i}$ the arrival delay of the image; $\mathrm{RM}_{i}$ is the rotation measure (RM) of the Faraday screen
in front of the image and $\delta\mathrm{RM}_{ie}$ its change at epoch $e$; the Gaussian factor is the depolarization by a dispersion
$\sigma_{\mathrm{RM},i}$ of rotation measures across the image~\cite{Burn:1966}; and $D_{ic}$ is the depolarization within a channel.
The topological term $n_{i}q$, with $n_{i} = s\,w_{i}$, and the achromatic nuisance $b_{i}$ enter identically, which is the degeneracy of Eq.~(\ref{supp:eq:obs}).
Equation~(\ref{supp:eq:forward}) is Eq.~(2) of the Letter with $M_{iekc} = \mu_{i}w_{ik}$, $P_{\mathrm{src},k} = S_{k}\,p_{k}\,e^{2i\left[\Theta_{k} + \Theta_{\mathrm{src}}(\tau_{ie})\right]}$,
$\mathrm{RM}_{iek} = \mathrm{RM}_{i} + \delta\mathrm{RM}_{ie}$ for one screen per image, and $D_{iekc} = e^{-2\sigma_{\mathrm{RM},i}^{2}\lambda_{c}^{4}}D_{ic}$.

The data are fitted in $Q$ and $U$ rather than in the angle $\Theta$. If an image contains components with different angles or Faraday depths,
the angle of their sum deviates from a $\lambda^{2}$ law and a straight-line fit to $\Theta\left(\lambda^{2}\right)$ is biased whereas a $Q-U$ fit is not. Furthermore, a fit in $Q$
and $U$ also removes the $n\pi$ ambiguity of angles and keeps the errors Gaussian at low signal-to-noise ratio.

Each nuisance is classified by its dependence on wavelength, the property on which multi-frequency data can discriminate. Achromatic terms (A) are indistinguishable from the signal in a single contrast; chromatic terms (N) follow a
known function of $\lambda$ that a wide band removes; complex terms (C) change the shape of $P\left(\lambda^{2}\right)$ and leave an
achromatic residual only if they are mis-modeled. The full set of considered nuisances at the radio band and their treatment is given in Table~\ref{supp:tab:nuis} and we move on to treating them individually below.

\begin{table*}[t]
\caption{Nuisance terms, their dependence on wavelength and their treatment. A term that averages is independent between epochs separated by more than its
correlation time whereas a static term is constant over a campaign.}
\label{supp:tab:nuis}
\renewcommand{\arraystretch}{1.15}
\begin{ruledtabular}
\begin{tabular}{lll>{\raggedright\arraybackslash}p{5.6cm}}
Term & Origin & Wavelength dependence & Treatment \\
\hline
A1 & source-angle variability over the delay & none & averages; removed by delay alignment \\
A2 & residual of A1 from the delay error & none & averages; floor of a delay-aligned model \\
A3 & absolute angle calibration & none & cancels in every contrast \\
A4 & gravitational rotation & none & $\lesssim10^{-6}~^{\circ}$; not modeled \\
N1 & Faraday rotation & $\lambda^{2}$ & one RM per image and epoch \\
N2 & plasma dispersion beyond $\lambda^{2}$ & $\lambda^{4}$ & negligible \\
N3 & dichroic absorption by dust & optical and infrared & negligible \\
N4 & Faraday variability not described by N1 & $\lambda^{2}$, within an epoch & modeled or propagated (Sec.~\ref{supp:sec:N}) \\
C1 & Faraday complexity & not $\lambda^{2}$ & $Q$, $U$ fit with a second component \\
C2 & microlensing of polarized structure & none; static & Stokes-map calculation (Sec.~\ref{supp:sec:C}) \\
C3 & bandwidth and beam depolarization & amplitude only & $D_{ic}$ and Burn factor of Eq.~(\ref{supp:eq:forward}) \\
\end{tabular}
\end{ruledtabular}
\end{table*}

\subsection{Achromatic terms (A)}
\label{supp:sec:A}
At $\lambda\to0$ every chromatic factor of Eq.~(\ref{supp:eq:forward}) is unity, and the intrinsic angle of image $i$ at epoch $e$ is
\begin{equation}
\Theta_{0,ie} = \Theta_{\mathrm{int}} + \Theta_{\mathrm{src}}\left(\tau_{ie}\right) + \Theta_{\mathrm{cal},e} + n_{i}q + b_{i},
\qquad b_{i} = \delta\Theta_{i} + \Theta_{\mathrm{g},i},
\label{supp:eq:theta0}
\end{equation}
where $\Theta_{\mathrm{int}}$ is the mean angle of the source, $\Theta_{\mathrm{cal},e}$ the error of the absolute angle calibration of the
observation, $\delta\Theta_{i}$ the static rotation produced by the microlensing weights $w_{ik}$ [Eq.~(\ref{supp:eq:stokesmap})] and
$\Theta_{\mathrm{g},i}$ the gravitational rotation along the path of image $i$. For two images observed at the same epoch,
\begin{equation}
\Delta\Theta_{ij,e} = \left(n_{i}-n_{j}\right)q + \left[\Theta_{\mathrm{src}}\left(\tau_{ie}\right) - \Theta_{\mathrm{src}}\left(\tau_{je}\right)\right]
+ b_{i} - b_{j} + \epsilon_{ij,e} .
\label{supp:eq:bij}
\end{equation}
The mean angle and the calibration error (A3) cancel. The bracket is the change of the source angle over the delay (A1, or A2 after
delay alignment), and $b_{i}-b_{j}$ contains the microlensing offset (C2, Sec.~\ref{supp:sec:C}) and the gravitational rotation (A4).
None of these terms depends on $\lambda$, and each enters Eq.~(\ref{supp:eq:bij}) exactly as $q$ does and they differ only in their
dependence on time. Chromatic and complex terms enter $\Delta\Theta_{ij,e}$ only through a mis-modeled fit.

The polarization angle of a compact radio source varies with time. We describe $\Theta_{\mathrm{src}}$ as a stationary Gaussian process in
source-frame time with structure function $D(d) = \left\langle\left[\Theta_{\mathrm{src}}(\tau + d) - \Theta_{\mathrm{src}}(\tau)\right]^{2}\right\rangle$,
so that the bracket of Eq.~(\ref{supp:eq:bij}) has rms
\begin{equation}
\sigma_{\mathrm{A1}} = \left[D\left(\frac{\Delta t}{1+z_s}\right)\right]^{1/2},
\qquad
\sigma_{\mathrm{A2}} = \left[D\left(\frac{\delta t}{1+z_s}\right)\right]^{1/2},
\label{supp:eq:A1A2}
\end{equation}
with $\Delta t$ the observed delay and $\delta t$ its uncertainty. A1 applies to a contrast formed at one epoch, as in the published analyses
of B$1152+199$~\cite{Basu:2021,Deshmukh:2026}. A2 applies when a joint model aligns the images in emission time, as in the analysis of
B$1608+656$ in Sec.~(\ref{supp:sec:quad}): the alignment removes A1 and leaves the change of the source angle over the delay error. A2 is not a term of a contrast formed
at one epoch, which does not use the delay. Both terms change from epoch to epoch and average over epochs separated by more than the
correlation time of the process.

The angle variability of neither source has been measured over its delay, so $D$ is modeled with two benchmarks: a rough process,
$D = 2\sigma_{\infty}^{2}\left[1 - e^{-d/\tau_{c}}\right]$, the damped random walk that describes the flux variability of
quasars~\cite{Kelly:2009apj}, with $\sigma_{\infty} = 1.09^{\circ}$ and $\tau_{c} = 120$~d, and a smooth process,
$D = 2\sigma_{\infty}^{2}\left[1 - e^{-d^{2}/2\tau_{c}^{2}}\right]$ with $\sigma_{\infty} = 6.0^{\circ}$ and $\tau_{c} = 50$~d, which corresponds to
an rms drift of $0.05^{\circ}$\,d$^{-1}$ in the observer frame of B$1608+656$. For B$1152+199$ ($\Delta t = 53.1$~d), a contrast formed at one
epoch carries A1 $= 0.68^{\circ}$ (rough) or $3.04^{\circ}$ (smooth) per epoch. At the 20-day spacing of the 2022 epochs the five contrasts
are correlated, and their mean carries $0.44^{\circ}$ rather than $0.68^{\circ}/\sqrt{5}$ for the rough process. For B$1608+656$
($\delta t = 1.5$~d), the delay-aligned model carries A2 $= 0.111^{\circ}$ (rough) or $0.075^{\circ}$ (smooth) per epoch, i.e.\ $0.024^{\circ}$
and $0.016^{\circ}$ for 21 independent epochs and a Monte Carlo of the complete joint fit with the smooth process gives
$0.0167 \pm 0.0011^{\circ}$. The rough process is the more demanding one for A2 despite its smaller amplitude, because its increments grow as
the square root of the lag rather than linearly.

An error of the absolute angle calibration (A3) rotates all images of one observation equally and cancels in Eq.~(\ref{supp:eq:bij}).
The angular momentum $J$ of the lens rotates the polarization along a path of impact parameter $b$ by
$\Theta_{\mathrm{g}} \sim 2GJ/\left(c^{3}b^{2}\right)$~\cite{Skrotskii:1957,Plebanski:1959zz,Sereno:2003nd}, i.e.\ $1.4\times10^{-7}~^{\circ}$ for
$J = Mvb$ with $M = 10^{11}\,M_{\odot}$, $v = 200$~km\,s$^{-1}$ and $b = 2.6$~kpc, and the transverse motion of the lens rotates it by about the
deflection angle times $v_{\perp}/c$~\cite{Lyutikov:2017qwm}, $4\times10^{-7}~^{\circ}$ for a deflection of $0.8''$ and $600$~km\,s$^{-1}$ (A4). Both are
six orders of magnitude below the quantum and are not modeled.

Residual instrumental leakage adds a fraction of Stokes $I$ to the
measured $Q$ and $U$. Images with different polarized fractions and angles
can acquire different biases, some of which can appear achromatic over
the fitted bands \cite{NRAO:VLApol,NRAO:VLAcal}. The forecasts assume
that the residual differential leakage is small at the required angle
precision (Sec.~\ref{supp:sec:followup}). The shared-calibration stress test
in Fig.~\ref{supp:fig:population}(a) illustrates the effect of a persistent
image-$D$ offset across targets.

\subsection{Chromatic terms (N) and the rotation-measure analysis}
\label{supp:sec:N}

Magnetized plasma along the path rotates the angle by $\mathrm{RM}\,\lambda^{2}$, with
$\mathrm{RM} = 0.812\int n_{e}B_{\parallel}\,dl$~rad\,m$^{-2}$ for $n_{e}$ in cm$^{-3}$, $B_{\parallel}$ in $\mu$G and $dl$ in
pc~\cite{Gardner:1966araa,Burn:1966}. A screen at redshift $z$ contributes $\mathrm{RM}/(1+z)^{2}$ in the observer frame (N1). Each image passes through
a different part of the lens galaxy and has its own RM. For B$1152+199$ a Stokes $Q$, $U$ fit with two Faraday components
per image at 1--8~GHz gives $9.7$ and $517$~rad\,m$^{-2}$ for A and B in 2012~\cite{Mao:2017}, and rotation-measure synthesis~\cite{Brentjens:2005rm}
of the 2022 epochs at $2$-$8$~GHz gives $19$ to $33$ and $518$ to $592$~rad\,m$^{-2}$~\cite{Deshmukh:2026}. For B$1608+656$ a single epoch at
$4.9$-$22.5$~GHz gives $-976$ to $-42$~rad\,m$^{-2}$ from a least-squares fit restricted to frequencies free of the $n\pi$ ambiguity~\cite{Mitra:2012},
which we adopt as the screens of the forecast.

Because $\Theta = \Theta_{0} + \mathrm{RM}\,x$ is linear in $x = \lambda^{2}$, a fit over a range of $x$ determines the slope and removes it from the
intercept whatever its size. With channel weights $\sigma_{c}^{-2}$, $W = \sum_{c}\sigma_{c}^{-2}$, weighted mean $\lambda_{\mathrm{eff}}^{2}$ and weighted
variance $V_{x}$ of $x_{c}$,
\begin{equation}
\mathrm{Var}(\mathrm{RM}) = \frac{1}{W V_{x}},
\qquad
\mathrm{Var}\left(\Theta_{0}\right) = \frac{1}{W}\left(1 + \frac{\lambda_{\mathrm{eff}}^{4}}{V_{x}}\right):
\label{supp:eq:lsq}
\end{equation}
the removal is unbiased, and its cost is the factor $\left(1 + \lambda_{\mathrm{eff}}^{4}/V_{x}\right)^{1/2}$ on the angle error, $1.5$ for uniform
channels over $2$-$8$~GHz, together with the transfer of any unmodeled error of the RM into $\Theta_{0}$ with coefficient
$\lambda_{\mathrm{eff}}^{2}$: an error of $20$~rad\,m$^{-2}$ moves $\Theta_{0}$ by $6.5^{\circ}$ at $2$-$8$~GHz and by $0.5^{\circ}$ at $8$-$26$~GHz.
Unwrapping the angle requires $|\mathrm{RM}|\,\delta x < \pi/2$ between adjacent channels, and the rotation-measure resolution is
$\simeq 2\sqrt{3}/\Delta x$ for a total range $\Delta x$~\cite{Brentjens:2005rm}. 
\begin{align}
\mathrm{Cov}\left(\mathrm{RM}, \Theta_{0}\right) &= \mathrm{Cov}\left(\mathrm{RM}, \Theta_{p}\right) - x_{p}\,\mathrm{Var}(\mathrm{RM}),
\label{supp:eq:covpivot}\\
\mathrm{Var}\left(\Theta_{0}\right) &= \mathrm{Var}\left(\Theta_{p}\right) + x_{p}^{2}\,\mathrm{Var}(\mathrm{RM}) - 2x_{p}\,\mathrm{Cov}\left(\Theta_{p}, \mathrm{RM}\right).
\label{supp:eq:varpivot}
\end{align}
The 2022 measurements of B$1152+199$~\cite{Deshmukh:2026} use as pivot $\lambda_{\mathrm{eff}}^{2}$, at which
$\mathrm{Cov}(\Theta_{p}, \mathrm{RM}) = 0$~\cite{Brentjens:2005rm}. The correlation between the intrinsic angle and the RM of one
epoch is then
\begin{equation}
r_{0} = -\frac{\lambda_{\mathrm{eff}}^{2}\,\sigma_{\mathrm{RM}}}{\left[\sigma_{\Theta}^{2} + \lambda_{\mathrm{eff}}^{4}\,\sigma_{\mathrm{RM}}^{2}\right]^{1/2}} .
\label{supp:eq:r0}
\end{equation}
For a line fit, Eq.~(\ref{supp:eq:r0}) reduces to $r_{0} = -\lambda_{\mathrm{eff}}^{2}\left(V_{x} + \lambda_{\mathrm{eff}}^{4}\right)^{-1/2}$, which
depends only on the coverage in $\lambda^{2}$: $r_{0} = -0.75$ for uniform channels over $2-8$~GHz.

Departures of cold-plasma propagation from the $\lambda^{2}$ law are of relative order $(\nu_{p}/\nu)^{2}\sim10^{-11}$ at gigahertz frequencies~\cite{Rybicki:1979} (N2)\footnote{ Vacuum birefringence in the magnetic field of the lens ~\cite{Weisskopf:1936,Heisenberg:1936nmg,Adler:1971wn} is of relative order $(\alpha_{\mathrm{EM}}/45\pi)(B/B_{c})^{2}\sim10^{-42}$ for $B\sim10\,\mu$G and converts linear into circular polarization rather than rotating the linear polarization angle.},
and dichroic absorption by aligned grains~\cite{Davis:1951zz,Serkowski:1975wav}, which acts in the optical and near infrared, is negligible at radio wavelengths (N3).
Neither is modeled and the closure test of Sec.~\ref{supp:sec:doublebudget} injects them with conservative amplitudes of $0.02^{\circ}$ and $0.01^{\circ}$.

A Faraday screen also changes with time (N4), and the treatment distinguishes what a per-epoch fit absorbs from what it does not. A change
of the screen \emph{between epochs} is fitted by one $\delta\mathrm{RM}_{ie}$ per image and epoch in Eq.~(\ref{supp:eq:forward}) under a
hierarchical Gaussian prior whose width is estimated from the data. Its only cost is the covariance of Eqs.~(\ref{supp:eq:covpivot}) and
(\ref{supp:eq:varpivot}), which remains in the reported error. An angle error that already contains the derotation term is never inflated by
it a second time. Structure \emph{within an epoch} is not described by one RM per epoch, i. e. the screen may change between the
observing sessions in which the bands of one epoch are taken, and the image may contain emission at more than one Faraday depth (C1). The
channel-level analysis adds, per image and epoch, a session screen, $P\to P\exp\left(2i\,\delta\mathrm{RM}^{\mathrm{s}}_{ie}\lambda^{2}\right)$
on the channels of the later session, with the session boundaries taken from the observing log and a hierarchical prior of fitted width
$\sigma_{\mathrm{s}}$, and a second Faraday component, $P\to P\left[1 + f_{ie}\exp\left(2i\,\delta\mathrm{RM}^{\mathrm{cx}}_{ie}\lambda^{2}\right)\right]$
with $0\le f_{ie}\le1$, where it is selected. Both share the intrinsic angle of the main component, so the topological term is unchanged.
Second components are selected conditionally on the joint model, with a threshold calibrated on null simulations at a false-selection rate
of $1\%$ per image and epoch ($\Delta\chi^{2}>10.53$ and Wilks' theorem~\cite{Wilks:1938} does not apply because $f = 0$ lies on a boundary).
The reported error is the Gauss--Newton error over the full parameter vector, so the cost of every additional parameter is included. Image-epochs whose reduced $\chi^{2}$ exceeds the 99th percentile of validated simulations are rejected rather than inflated. Section~\ref{supp:sec:quadfaraday} gives the validation of this treatment and its cost on a realistic schedule.

When only per-epoch pairs $\left(\mathrm{RM}_{e}, \Theta_{0,e}\right)$ are available, as for the published B$1152+199$ measurements, the
same structure is represented by a hierarchical model of the pairs,
\begin{equation}
\begin{aligned}
\mathrm{RM}_{e} &= \overline{\mathrm{RM}} + v_{e} + \epsilon^{\mathrm{RM}}_{e} + d_{e},\\
\Theta_{0,e} &= c - \lambda_{\mathrm{eff}}^{2}\left(\epsilon^{\mathrm{RM}}_{e} + d_{e}\right) + g_{e} + u_{e},
\end{aligned}
\label{supp:eq:hier}
\end{equation}
where, $v_{e}\sim\mathcal{N}\left(0, \tau_{\mathrm{RM}}^{2}\right)$ is a change of the screen between epochs, absorbed and absent from
$\Theta_{0}$; $\epsilon^{\mathrm{RM}}_{e}$ and $g_{e}$ are the quoted errors; $d_{e}\sim\mathcal{N}\left(0, s^{2}\right)$ is an unmodelled
error of the per-epoch RM; and $u_{e}\sim\mathcal{N}\left(0, w^{2}\right)$ is an excess achromatic scatter, which contains the
source variability A1. Equation~(\ref{supp:eq:hier}) is the reduction of the channel-level model to per-epoch summaries: $s$ and $w$ are the
quantities that session screens and second components resolve when channel data are fitted \footnote{The physical origin of any inferred variability is model-dependent at this level and we do not interpret them in this work.}. Table~\ref{supp:tab:faraday} compares the two applications of this treatment: B$1152+199$, where only per-epoch summaries exist (Sec.~\ref{supp:sec:doublefaraday}), and the
channel-level forecast of B$1608+656$ (Sec.~\ref{supp:sec:quadfaraday}).
\begin{table*}[t]
\caption{Faraday variability (N4) in the two systems. The \emph{pull} is the rms of (estimate $-$ truth)/(reported error) of the topological amplitude over independent
simulations (unity for a calibrated error). The \emph{coverage} is the fraction of simulations whose $68\%$ or $95\%$ interval contains the truth. Ranges in parentheses
are $16$--$84\%$.}
\label{supp:tab:faraday}
\renewcommand{\arraystretch}{1.5}
\begin{ruledtabular}
\begin{tabular}{>{\raggedright\arraybackslash}p{2.9cm}>{\raggedright\arraybackslash}p{6.8cm}>{\raggedright\arraybackslash}p{6.8cm}}
 & CLASS~B$1152+199$: measured, per-epoch  & CLASS~B$1608+656$: forecast, channel-level $Q$,$U$ \\
\hline
Data & six epochs of RM, $\Theta_{0}$ and $\Delta\Theta$ with quoted errors; 2012 at $1$-$8$~GHz, 2022 at $2$-$8$~GHz & simulated $Q$, $U$; validation with 12 epochs
at $2$-$18$~GHz; forecast with 21 epochs at $X$, $Ku$, $K$ over 4.4~yr \\
Change between epochs & absorbed by $v_{e}$ of Eq.~(\ref{supp:eq:hier}), width $\tau_{\mathrm{RM}}$ & absorbed by $\delta\mathrm{RM}_{ie}$ under a hierarchical prior \\
Structure within an epoch & $s$ and $w$ of Eq.~(\ref{supp:eq:hier}) & session screen of width $\sigma_{\mathrm{s}}$; second component if $\Delta\chi^{2}>10.53$; fits with
reduced $\chi^{2}>1.119$ rejected \\
Scales & fitted: $s = 19.0$ ($4.6$--$42.1$)~rad\,m$^{-2}$, added error $8.2^{\circ}$ per epoch & injected: $30$ and $10$~rad\,m$^{-2}$ between epochs and sessions;
second component of weight $0.15$ at $150$~rad\,m$^{-2}$ \\
Calibration & coverage $0.76$--$0.90$ ($68\%$) and $0.98$--$1.00$ ($95\%$) & pull $1.03\pm0.07$ and $1.02\pm0.07$; coverage $0.68$ and $0.69$ ($68\%$), $0.93$ and
$0.96$ ($95\%$) \\
Robustness & over seven priors: added error $3.5^{\circ}$--$8.2^{\circ}$, $U_{95} = 8.11^{\circ}$--$9.70^{\circ}$ & thermal-noise tests outside the validated models ($40$ per case):: pull $0.99$--$1.08$; session
change with second component $1.03\pm0.12$ at acceptance $0.97$, $|b|<0.045^{\circ}$; strong combined case rejected (acceptance $0.17$) \\
Cost & $U_{95}$ from $7.51^{\circ}$ to $9.60^{\circ}$ & amplitude error $+30\%$; $\mathcal{A}_{E,95}$ from $1.44$ to $1.49$ at $1008$~h \\
\end{tabular}
\end{ruledtabular}
\end{table*}

\subsection{Complex terms (C): Faraday complexity and microlensing}
\label{supp:sec:C}

\subsubsection{Faraday complexity and depolarization}

A single uniform screen multiplies $P$ by $e^{2i\mathrm{RM}\lambda^{2}}$. Emission at more than one Faraday depth $\phi_{k}$ (C1), from components
behind different screens or from plasma that both emits and rotates, gives $P = \sum_{k}P_{k}\,e^{2i\left(\Theta_{k} + \phi_{k}\lambda^{2}\right)}$,
whose angle is not linear in $\lambda^{2}$ and whose modulus oscillates~\cite{Burn:1966,Sokoloff:1998dep}. A line fit to $\Theta\left(\lambda^{2}\right)$ is then
biased, and rotation-measure synthesis returns a broadened or multiply peaked Faraday spectrum, whereas a fit of $Q$ and $U$ with the
components as parameters is not biased~\cite{Farnsworth:2011int,OSullivan:2012com,Sun:2015cmp}. For the two-component structure of
B$1152+199$~\cite{Mao:2017} a line fit is offset by $+4.26^{\circ}$, and a $Q$, $U$ fit with two components recovers the injected angle to within
$0.03^{\circ}$.

Three mechanisms reduce $|P|$ (C3). A dispersion $\sigma_{\mathrm{RM},i}$ of rotation measures across the beam gives the factor
$e^{-2\sigma_{\mathrm{RM},i}^{2}\lambda^{4}}$ of Eq.~(\ref{supp:eq:forward})~\cite{Burn:1966}; emitting and rotating plasma of uniform depth $\phi$ gives
$\sin\left(\phi\lambda^{2}\right)/\left(\phi\lambda^{2}\right)$ and rotates the angle by $\phi\lambda^{2}/2$, a $\lambda^{2}$ law absorbed by N1. Rotation
within a channel of width $\delta\nu_{c}$ gives
\begin{equation}
D_{ic} = \frac{\sin\left(\mathrm{RM}_{i}\,\delta\lambda_{c}^{2}\right)}{\mathrm{RM}_{i}\,\delta\lambda_{c}^{2}},
\qquad
\delta\lambda_{c}^{2} = \frac{2c^{2}\,\delta\nu_{c}}{\nu_{c}^{3}},
\label{supp:eq:Dc}
\end{equation}
which is evaluated at the RM of each image and epoch. The first and the last are real factors and they set how much polarized
signal remains at long wavelengths but do not rotate the angle.

\subsubsection{Microlensing}    
Stars in the lens galaxy magnify different parts of the source differently in each image (C2). If the polarized emission has internal structure,
each image sees a different weighted sum, and its net angle is offset by a different, achromatic amount. For each image the same source fields
$I$, $Q$ and $U$ are convolved with an independent magnification map $m_{i}(\bm{y})$, and the angle is formed from the full complex sum,
\begin{equation}
\begin{split}
P_{i}(\bm{s}) &= \sum_{\bm{y}} m_{i}(\bm{y})\,P(\bm{y} - \bm{s}),\\
\delta\Theta_{i}(\bm{s}) &= \frac{1}{2}\arg\left[\frac{P_{i}(\bm{s})}{\sum_{\bm{y}}P(\bm{y})}\right],
\end{split}
\label{supp:eq:stokesmap}
\end{equation}
with $\bm{s}$ the position of the source on the map. The rms of $\delta\Theta_{i}$ over positions is the offset of the image, and it enters
$b_{i}$ of Eq.~(\ref{supp:eq:theta0}). The parity of an image reverses its orientation on the sky for all components alike and is not a rotation of
the angle. The small-perturbation angle $\frac{1}{2}\mathrm{Im}\left(\delta P_{i}/P_{i,0}\right)$ fails near cancellation of the net polarization,
which is why the full sum is the reference calculation. The maps are generated by inverse ray shooting~\cite{Kayser:1986,Schneider:1987,Wambsganss:1990}
through random star fields with the convergence $\kappa$ and shear $\gamma$ of the macro-model at each image, a fraction $f_{\star}$ of $\kappa$
being in stars. The lengths are in units of
\begin{equation}
R_{E} = \left[\frac{4GM}{c^{2}}\,\frac{D_{s}D_{ls}}{D_{l}}\right]^{1/2},
\label{supp:eq:RE}
\end{equation}
$8.28\times10^{-3}$~pc for B$1152+199$ and $7.49\times10^{-3}$~pc for B$1608+656$ at $M = 0.3\,M_{\odot}$. Both lenses use the same engine and priors: $f_{\star}\in\left\{0.1, 0.2, 0.3\right\}$ with $0.2$ as the central value, a population prior based on
$0.20\pm0.05$~\cite{Jimenez-Vicente:2015} and not a measurement at the image positions, $M\in\left\{0.1, 0.3, 1\right\}M_{\odot}$, and a transverse
velocity of $600$~km\,s$^{-1}$. A source component is a circular Gaussian of per-axis width $\sigma$, with half-light radius $1.18\,\sigma$. All sizes and
coherence lengths are source-plane quantities in this convention.

Where the source extends beyond the largest map, the offset is the exact first-order
result, i.e.\ the small-perturbation variance with its full spatial covariance,
\begin{equation}
\mathrm{Var}\left(\delta\Theta_{i}\right) = \frac{\int d^{2}y\,d^{2}y'\,W_{i}(\bm{y})\,C_{\mu,i}\left(\bm{y}, \bm{y}'\right)\,W_{i}\left(\bm{y}'\right)}{4\left|P_{i,0}\right|^{2}},
\qquad W_{i} = \mathrm{Im}\left[e^{-2i\Theta_{i,0}}P\right],
\label{supp:eq:fovar}
\end{equation}
with $C_{\mu,i}$ the covariance of the magnification fluctuations, evaluated in Fourier space from the anisotropic power spectrum of the map. It is multiplied by the ratio of map to first-order results $C_{F}$, calibrated for each source family and tending to unity above $16\,R_{E}$. A scalar
prescription proportional to the inverse structure scale assumes an isotropic magnification spectrum. For ordered structure the exact result depends on
the orientation of the structure relative to the shear and differs from it by factors of $0.3$ to $1.8$, so ordered results are averaged over
orientation and no calibration is transferred between families.

\emph{Mechanisms of low polarization.} The observed polarized fraction does not fix the response. Four mechanisms give the same low fraction with different
microlensing responses: intrinsically low but ordered polarization, whose response does not depend on the fraction; dilution by unpolarized emission, which
leaves the response unchanged (adding an unpolarized halo carrying $90\%$ of the flux changes the angle by less than $10^{-6}$~rad); Faraday depolarization,
which is strongest at long wavelengths and is propagated through the forward model; and cancellation within a tangled field, for which the response scales
as the inverse of the net polarization. A source of uniform angle shows no offset ($|\delta\Theta|\le2.2\times10^{-15}$~rad in every case): microlensing
rotates the net angle only through structure. Four source families span these cases: (a) two components separated by $5\sigma$ with angles $30^{\circ}$ apart;
(b) a linear gradient of the angle of $0.35$~rad per $\sigma$, and $1$~rad per $\sigma$ as a steep variant; (c) a tangled field with few cells across the
source ($\sigma/\ell_{c} = 2.5$), conditioned on an observed-to-local polarized fraction $p_{\mathrm{obs}}/p_{\mathrm{loc}} = 0.2$; (d) a tangled field with
many cells ($\sigma/\ell_{c} = 16$), conditioned on $p_{\mathrm{obs}}/p_{\mathrm{loc}} = 0.03$, where $\ell_{c}$ is the coherence length of the field.

\emph{Time covariance.} The campaign mean of an offset that changes along the source track has variance
\begin{equation}
\mathrm{Var}\left(\overline{\delta\Theta}_{i}\right) = \sum_{e,e'} a_{e}a_{e'}\,K_{i}\left(t_{e}, t_{e'}\right),\qquad \sum_{e}a_{e} = 1,
\label{supp:eq:timecov}
\end{equation}
with $K_{i}$ the covariance of $\delta\Theta_{i}$ along the track and $a_{e}$ the normalized epoch weights. We evaluate Eq.~(\ref{supp:eq:timecov}) directly on the maps,
sampling straight tracks at the actual epochs of each campaign, with the effective source-plane velocity $v_{\mathrm{src}} = v_{\perp}D_{s}/\left[(1+z_{l})D_{l}\right]$
in observer time. Over the $4.4$~yr of the B$1608+656$ campaign the source moves by $0.27\,R_{E}$ at $600$~km\,s$^{-1}$, and between the 2012 and 2022 epochs of B$1152+199$ by $0.69\,R_{E}$. The variance of the campaign mean relative to one epoch, $f_{\mathrm{stat}}$, is then $0.99$ or more for B$1608+656$ and $0.93$ or more for B$1152+199$ for every width of $0.5\,R_{E}$ or more, and every width allowed by the size bounds below is larger. The microlensing offsets are therefore static. The exponential model, which assumes de-correlation over one source width, underestimates $f_{\mathrm{stat}}$ by up to a factor of $1.4$ in the same range: the offset is correlated over the scale of the magnification pattern as well as over the source width. The continuous exponential model $f_{\mathrm{stat}} = 2\left(x - 1 + e^{-x}\right)/x^{2}$, $x = T/t_{\mathrm{dec}}$, is used only as a
comparison. Gravitational magnification is achromatic, but the structure of the source may differ between frequencies. Thus, the sizes and families above are 
assigned to the polarized emission at the frequencies that dominate each fit.

\begin{table*}[!htbp]
\caption{Microlensing inputs and results. Widths $\sigma$ are per-axis Gaussian widths in the source plane. The four lower bounds are for
$\left(T_{b}, \delta\right) = \left(4.1\times10^{10}~\mathrm{K}, 1\right)$, $\left(4.1\times10^{10}~\mathrm{K}, 10\right)$, $\left(10^{12}~\mathrm{K}, 1\right)$,
$\left(10^{12}~\mathrm{K}, 10\right)$. Offsets are rms values at $f_{\star} = 0.2$ and $M = 0.3\,M_{\odot}$: differential ($A$ against $B$) for B$1152+199$, per image
(range over the four images) for B$1608+656$.}
\label{supp:tab:micro}
\renewcommand{\arraystretch}{1.2}
\begin{ruledtabular}
\begin{tabular}{>{\raggedright\arraybackslash}p{3.4cm}>{\raggedright\arraybackslash}p{6.0cm}>{\raggedright\arraybackslash}p{7.1cm}}
 & CLASS~B$1152+199$ & CLASS~B$1608+656$ \\
\hline
Macro-model & singular isothermal sphere (SIS) & two isothermal ellipsoids, external shear \\
$\left(\kappa, \gamma, \mu\right)$ & $A$: $(0.337, 0.337, 3.07)$; $B$: $(0.97, 0.97, -1.06)$ & $A$: $(0.43, 0.41, 6.38)$; $B$: $(0.35, 0.29, 2.93)$;
$C$: $(0.68, 0.66, -3.04)$; $D$: $(0.87, 0.83, -1.50)$ \\
$R_{E}$ at $0.3\,M_{\odot}$; maps & $8.28\times10^{-3}$~pc; 40 & $7.49\times10^{-3}$~pc; 64 \\
\hline
\multicolumn{3}{l}{\textit{Source width $\sigma$ (pc)}} \\
Lower bound, total flux & $0.341$, $0.108$, $0.069$, $0.022$ & $0.222$, $0.070$, $0.045$, $0.014$ \\
Lower bound, polarized flux & $0.133$, $0.042$, $0.027$, $0.0085$ & $0.019$, $0.0061$, $0.0039$, $0.0012$ \\
Upper bound, VLBI & $0.69$ (stretched), $2.1$ (other) & $1.5$ ($A$) to $6.5$ ($D$) (stretched), about $9$ (other) \\
\hline
\multicolumn{3}{l}{\textit{rms offset (deg)}} \\
 & $\sigma = 0.341$~pc & $\sigma = 1$~pc; $\sigma = 0.1$~pc \\
Two components & $0.11$ & $0.022$--$0.026$; $0.22$--$0.26$ \\
Gradient & $0.15$ & $0.030$--$0.036$; $0.30$--$0.36$ \\
Steep gradient & $1.4$ & --- \\
Tangled, $p_{\mathrm{obs}}/p_{\mathrm{loc}} = 0.2$ & $0.93$ & $0.18$--$0.22$; $1.6$--$1.9$ \\
Tangled, $p_{\mathrm{obs}}/p_{\mathrm{loc}} = 0.03$ & $4.7$ & $1.15$--$1.37$; $7.4$--$8.8$ \\
Faraday-structured source & $0.12$--$3.8$ ($2$-$8$~GHz) & $0.07$--$0.56$ ($8$-$26$~GHz) \\
\end{tabular}
\end{ruledtabular}
\end{table*}

\emph{Size of the emitting region.} The size of the polarized region is not measured for either source; bounds follow from the brightness temperature and from VLBI
images. A component of observed flux density $S$ at frequency $\nu$ whose intrinsic peak brightness temperature does not exceed $T_{b}$ has a source-plane width of at
least
\begin{equation}
\sigma_{\min} = \frac{R_{\min}}{\sqrt{2}},\qquad
R_{\min} = D_{S}\left[\frac{(1+z_s)\,S\,c^{2}}{2\pi k_{B}\,\delta\,|\mu|\,T_{b}\,\nu^{2}}\right]^{1/2},
\label{supp:eq:tb}
\end{equation}
where $R_{\min}$ is the radius of a uniform disc of the same peak brightness, $\delta$ the Doppler factor of the emitting region, $k_{B}$ the Boltzmann constant and
$\mu$ the magnification. Lensing conserves surface brightness, so the source-plane bound carries $|\mu|$ explicitly. The factor $1/\sqrt{2}$ converts the disc to a
Gaussian of the same peak brightness, which is the quantity that a brightness ceiling limits. We use two ceilings here, the median intrinsic brightness temperature of
compact cores, $4.1\times10^{10}$~K~\cite{Homan:2021}, and the inverse-Compton limit $10^{12}$~K~\cite{Kellermann:1969}, each with $\delta = 1$ and $10$. The bound applies
to the component whose \emph{total} flux enters Eq.~(\ref{supp:eq:tb}). Inserting the polarized flux alone bounds only a compact polarized sub-component, because the
polarized brightness cannot exceed the total, and gives a weaker, conditional limit. A bound derived at one frequency does not constrain a sub-component that dominates at a higher frequency. Since the offsets grow as the source shrinks, these bounds delimit the largest microlensing offset that cannot be excluded. Table~\ref{supp:tab:micro} lists the inputs and results of this calculation for both lenses (which we deal with individually in Secs.~\ref{supp:sec:doublemicro} and \ref{supp:sec:quadmicro} respectively).

\section{The doubly imaged system CLASS B1152+199}
\label{supp:sec:double}

\subsection{System, data and estimator}
\label{supp:sec:doubledata}

CLASS~B$1152+199$ is a quasar at $z_s = 1.019$ lensed by a galaxy at $z_l = 0.439$ into two images, $A$ and $B$, separated by $1.56''$, with a flux ratio of $2.88\pm0.03$ and
fractional polarizations of $2.85\%$ and $1.37\%$ at $4.1$~GHz~\cite{Deshmukh:2026}. Image $B$ passes close to the lens and has a RM near $520$~rad\,m$^{-2}$, against
$10$ to $30$~rad\,m$^{-2}$ for $A$. The model delay is $35.9\pm2.0\,h^{-1}$~d~\cite{Rusin:2002}, i.e.\ $53.1$~d observed and $26.3$~d in the source frame. The data are six epochs of
broadband polarimetry with the Very Large Array (VLA): one in 2012 at $1$--$8$~GHz~\cite{Mao:2017}, described by two Faraday components per image and analysed for birefringence in
Ref.~\cite{Basu:2021}, and five at $20$-day spacing in 2022~\cite{Deshmukh:2026}, the five execution blocks of one scheduling block of VLA project 22A-059 in the A configuration. In each 2022
epoch the C, L and S bands were observed in sequence within $36$~min out of which only $2$--$8$~GHz is analysed, because the two images blend in the L band. We use the per-epoch rotation measures,
intrinsic angles and differential angles with their quoted errors as published~\cite{Basu:2021,Deshmukh:2026}. Their covariance is reconstructed from
Eqs.~(\ref{supp:eq:covpivot})--(\ref{supp:eq:r0}), and the part not described by the quoted errors enters through Eq.~(\ref{supp:eq:hier}). In this role B$1152+199$ is an estimator
benchmark on real data: it fixes the conventions of the estimator, demonstrates the degeneracy of a two-image measurement (Sec.~\ref{supp:sec:doublebudget}) and calibrates the
nuisance budget.

Both published analyses draw each angle from the axial density $p(\Theta)\propto\exp\left[\kappa\cos2\left(\Theta - \mu\right)\right]$ with concentration $\kappa = 1/\sigma^{2}$
($\sigma$ in radians), form differential angles, and combine them with a weighted directional mean. With these conventions the published medians $+1.04^{\circ}$, $+2.73^{\circ}$ and
$+2.21^{\circ}$ and 97.5th percentiles $8.71^{\circ}$, $5.39^{\circ}$ and $5.16^{\circ}$ (2012; 2022, five epochs; six epochs) are reproduced as $+1.07^{\circ}$, $+2.77^{\circ}$, $+2.27^{\circ}$
and $8.68^{\circ}$, $5.38^{\circ}$, $5.19^{\circ}$ respectively. The reproductions are not used for inference.

Three properties of these estimators are corrected. First, because the argument of the cosine is $2\Theta$, draws with $\kappa = 1/\sigma^{2}$ have a standard deviation of
$\sigma/2$, not $\sigma$, for every $\sigma$ from $1^{\circ}$ to $20^{\circ}$. Throughout we characterize an angle by the half-width $h$ of its central $68\%$ interval, which equals the
standard deviation for a Gaussian, and draw it with the concentration that reproduces $h$, $\kappa\simeq1/\left(4h^{2}\right)$ for $h\lesssim10^{\circ}$ and solved numerically above, 
called the matched concentration. Whether a published uncertainty is a standard deviation, a half-width or an interval is checked before it is matched. Second, of the three
contrasts that the 2012 estimator averages, only the like-component contrasts $\Delta\Theta_{1} = \Theta_{A1} - \Theta_{B1}$ and $\Delta\Theta_{2} = \Theta_{A2} - \Theta_{B2}$ respond to a
rotation between the images: a known rotation of image $A$ is recovered by them with slopes $1.000$ and $1.000$ when injected into the component angles, and $1.009$ and $0.995$ when
injected into the Stokes vector of a two-component forward model. The cross-component difference $\Delta\Theta_{12} = \left(\Theta_{A1} - \Theta_{A2}\right) - \left(\Theta_{B1} -
\Theta_{B2}\right)$ has zero response ($0$; $0.013$), so including it lowers the response of the estimator of Ref.~\cite{Basu:2021} to $0.780$; the six-epoch combination of
Ref.~\cite{Deshmukh:2026} has response $0.940$. Our signal estimator, the inverse-variance mean of $\Delta\Theta_{1}$ and $\Delta\Theta_{2}$, has response $1.000$. Third, among the
readings of the conventions that the published texts allow, only $\kappa = 1/h^{2}$ reproduces the limits of Ref.~\cite{Deshmukh:2026}\footnote{No single reading reproduces all lower interval
edges of Ref.~\cite{Basu:2021} and we do not attribute these differences.}. With the matched concentration and the signal estimator the 2012 epoch gives $\Delta\Theta = -1.75^{\circ}$, $h =
9.1^{\circ}$ and a $95\%$ interval $\left[-19.8, +16.4\right]^{\circ}$, against $+1.07^{\circ}$, $h = 3.8^{\circ}$ and $\left[-6.5, +8.7\right]^{\circ}$ with the published conventions. In the coming subsections, we discuss in detail the Faraday and microlensing nuisances followed by the total nuisance budget for the CLASS B1152+199 system and its conditional reach on the anomaly coefficient.

\subsection{Faraday rotation, variability and the combined result}
\label{supp:sec:doublefaraday}

The per-epoch rotation measures of image $A$ are inconsistent with a constant ($\chi^{2} = 37.3$ for $4$~d.o.f, $p = 1.5\times10^{-7}$), and less strongly, so are those of image $B$
($\chi^{2} = 12.3$ for $4$~d.o.f, $p = 0.015$). The random-effects widths are $4.3$ ($95\%$: $2.3$--$9.9$)~rad\,m$^{-2}$ and $20$ ($0$--$56$)~rad\,m$^{-2}$. Over the epochs the intrinsic angles
anti-correlate with the rotation measures, with correlation coefficients $-0.93$ for $A$, $-0.95$ for $B$ and $-0.94$ for the differential pair. Equation~(\ref{supp:eq:r0}) with the quoted
errors alone gives $r_{0} = -0.77$, $-0.87$ and $-0.87$, and the observed values lie inside the distributions expected for five epochs ($p = 0.22$, $0.31$ and $0.35$). Most of the
anti-correlation is therefore produced by the extrapolation to $\lambda = 0$, and five epochs do not distinguish a real change of the screens from an error of the per-epoch fits. Since
the bands of one epoch were observed within $36$~min, a change of the screen within an epoch is unlikely, and the unmodeled error of the per-epoch RM is most plausibly
that of a single-peak rotation-measure synthesis applied to a source with two Faraday components (Sec.~\ref{supp:sec:C}).

\begin{figure*}[t]
\centering
\includegraphics[width=0.92\textwidth]{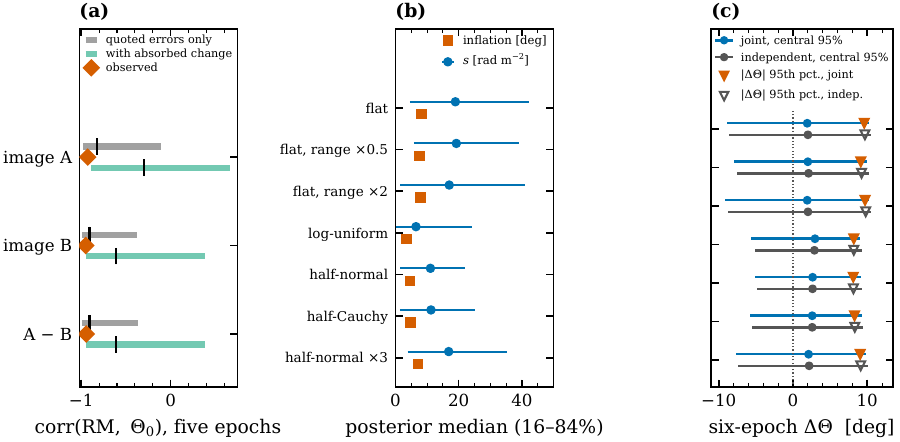}
\caption{Faraday variability in CLASS~B$1152+199$. (a) Correlation coefficient between $\Theta_{0}$ and RM over the five 2022 epochs for image $A$, image $B$ and the differential pair: observed
(diamonds) against the $90\%$ range expected from the extrapolation alone, Eq.~(\ref{supp:eq:r0}), with the quoted errors (grey) and with an absorbed change of the screen added (colour).
(b) Posterior median and $16$--$84\%$ range of the unmodelled rotation-measure error $s$ (circles) and posterior median of the added per-epoch error (squares) for the seven priors on the
scales of Eq.~(\ref{supp:eq:hier}) described in the text. (c) Six-epoch $\Delta\Theta$ with the joint covariance and with the epochs treated as independent: central $95\%$ intervals and
$95$th percentiles of $|\Delta\Theta|$.}
\label{supp:fig:faradayjoint}
\end{figure*}

The model of Equation~(\ref{supp:eq:hier}) is fitted to the differential pair with a bi-variate Gaussian likelihood per epoch, whose covariance follows
Eqs.~(\ref{supp:eq:covpivot})--(\ref{supp:eq:varpivot}), and the means profiled by generalized least squares where only $s$ and $w$ enter the contrast. No error is counted
twice: the published half-widths of $\Delta\Theta$ equal $\left[\sigma_{\Theta,A}^{2} + \sigma_{\Theta,B}^{2} + \lambda_{\mathrm{eff}}^{4}\left(\sigma_{\mathrm{RM},A}^{2} +
\sigma_{\mathrm{RM},B}^{2}\right)\right]^{1/2}$ to within $0.15^{\circ}$, and the likelihood keeps $\sigma_{\Theta}$ and $\sigma_{\mathrm{RM}}$ separate. Five epochs constrain the three
scales $\left(\tau_{\mathrm{RM}}, s, w\right)$ weakly, so the analysis was repeated under seven priors on them: flat on the fiducial grid and on half and twice its range;
log-uniform with a floor at a tenth of the median quoted error; half-normal and half-Cauchy~\cite{Gelman:2006ba} with a scale equal to the median quoted error; and a
half-normal three times wider. The flat prior on the fiducial grid gives the widest interval and is adopted. Because the scales are inferred from the same epochs whose
combination they inflate, the complete procedure was repeated on $300$ pseudo-data sets for each of three sets of true scales, and it does not under-cover.
Table~\ref{supp:tab:faraday} gives the fitted scales, the coverage and the dependence on the prior, and Fig.~\ref{supp:fig:faradayjoint} the posteriors. Splitting $w$ into
A1 and a free remainder, or correlating the errors of the two images by $\pm0.3$, changes the five-epoch median by at most $0.06^{\circ}$ and $U_{95}$ by at most $0.4^{\circ}$.

The 2022 epochs are combined with the joint covariance of each epoch's pair $\left(\Delta\mathrm{RM}, \Delta\Theta\right)$: for every $\left(\tau_{\mathrm{RM}}, s, w\right)$ the
generalized-least-squares intercept is computed, and the intercepts are mixed over the posterior of the scales. The 2012 epoch enters as its validated posterior without this inflation,
since the covariance of its angles and rotation measures is part of its two-component posterior, and the six epochs are combined by an inverse-variance orientation mean. The result is
\begin{equation}
\Delta\Theta = +1.92^{\circ},\qquad 95\%~\text{interval}~\left[-8.73, +10.08\right]^{\circ},\qquad U_{95} = 9.60^{\circ},
\label{supp:eq:doubleresult}
\end{equation}
consistent with zero. Over the seven priors the median ranges from $+1.92^{\circ}$ to $+2.97^{\circ}$ and $U_{95}$ from $8.11^{\circ}$ to $9.70^{\circ}$; with the quoted errors only
($s = w = 0$), the median is $+3.58^{\circ}$ and $U_{95} = 7.51^{\circ}$. Treating the five epochs as independent instead of using the joint covariance changes the median and $U_{95}$ by at
most $0.1^{\circ}$ and an interval edge by at most $0.54^{\circ}$. For a narrow symmetric distribution the signed percentile $\mathrm{UL}_{95}$ slightly over-covers the magnitude ($0.975$
for the quoted-error combination); for the validated 2012 epoch, whose distribution is wide and displaced from zero, it covers only $0.919$, which is why $U_{95}$ is used.

\subsection{Microlensing of the two images}
\label{supp:sec:doublemicro}

\begin{figure*}[t]
\centering
\includegraphics[width=0.9\textwidth]{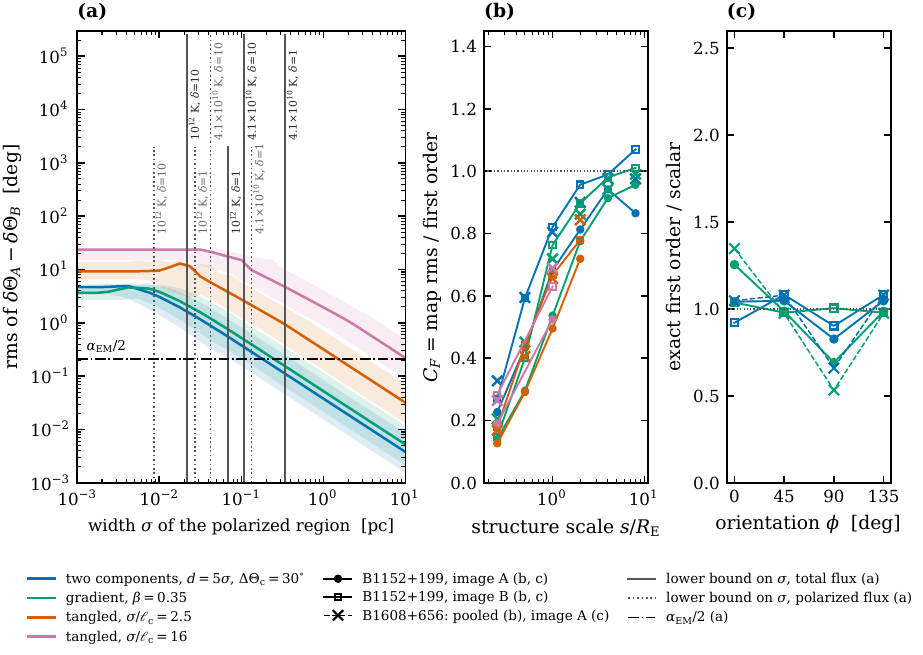}
\caption{Stokes-map microlensing of CLASS~B$1152+199$. (a) Differential offset against the Gaussian width of the polarized region for the four families at $f_{\star} = 0.2$, $M = 0.3\,M_{\odot}$, with the range over
$f_{\star} = 0.1$--$0.3$ and $M = 0.1$--$1\,M_{\odot}$ (bands). Solid vertical lines are the brightness-temperature lower bounds on the total-intensity component, dotted lines the weaker bounds from the polarized
flux alone. (b) Map-to-first-order ratio $C_{F}$ per family for both images of B$1152+199$ and for B$1608+656$. (c) Exact first-order result over the scalar prescription against the orientation of ordered structure.}
\label{supp:fig:doublemicro}
\end{figure*}

The calculation of Sec.~\ref{supp:sec:C} is applied with an SIS as the macro-model, which reproduces the flux ratio. Table~\ref{supp:tab:micro} lists the
local convergence, shear and magnification, the size bounds and the offsets. Forty maps were generated ($f_{\star} = 0.1$, $0.2$, $0.3$, and $1$ as an upper bracket, with widths
$48$ and $192\,R_{E}$; $288$ to $21\,897$ stars) and mean magnifications within $5\%$ of the macro-model. They agree with an independent ray-shooting code within the scatter
between maps, and $C_{F}$ agrees with that of B$1608+656$ within $10$--$20\%$ above $2\,R_{E}$ (Fig.~\ref{supp:fig:doublemicro}b). The shear axes of the two images are parallel,
so the orientation of the source is shared and the differential offset is the quadrature sum of the offsets of the two images. For every allowed width it is static over the
2022 campaign and between 2012 and 2022. The lower bounds follow from Eq.~(\ref{supp:eq:tb}) with the total flux density of the VLBI core of image $A$, $33.95$~mJy at
$8.4$~GHz~\cite{Zhang:2022}, and $|\mu_{A}| = 3.07$, and, for a compact polarized sub-component, with the polarized flux density of $1.24$~mJy at $4.11$~GHz. At the largest
total-intensity lower bound, $\sigma\ge0.341$~pc ($41\,R_{E}$), the differential offset ranges from $0.11^{\circ}$ (two components; $0.05^{\circ}$--$0.25^{\circ}$ over $f_{\star}$
and $M$) to $4.7^{\circ}$ (tangled field, $p_{\mathrm{obs}}/p_{\mathrm{loc}} = 0.03$). At the smallest bound, $\sigma\ge0.0085$~pc ($1.0\,R_{E}$) for a compact polarized
sub-component, it reaches $3.4^{\circ}$ to $30^{\circ}$ across the families, and $33^{\circ}$ at the edge of the $f_{\star}$ and $M$ range (Fig.~\ref{supp:fig:doublemicro}a).

The total flux density of the VLBI core of image $A$ is $33.95$~mJy at $8.4$~GHz~\cite{Zhang:2022}. With $|\mu_{A}| = 3.07$, Eq.~(\ref{supp:eq:tb}) gives the lower bounds $\sigma\ge0.341$, $0.108$,
$0.069$ and $0.022$~pc on the emitting region for $\left(T_{b}, \delta\right) = \left(4.1\times10^{10}~\mathrm{K}, 1\right)$, $\left(4.1\times10^{10}~\mathrm{K}, 10\right)$,
$\left(10^{12}~\mathrm{K}, 1\right)$ and $\left(10^{12}~\mathrm{K}, 10\right)$, i.e.\ $41$, $13$, $8.3$ and $2.6\,R_{E}$. The polarized flux density of $1.24$~mJy at $4.11$~GHz alone bounds a compact
polarized sub-component at $\sigma\ge0.133$, $0.042$, $0.027$ and $0.0085$~pc. The core is not resolved in the published VLBI image, if its de-convolved size is below half the restoring beam,
$\sigma\le0.69$~pc along the stretched direction and $\sigma\le2.1$~pc along the other. Figure~\ref{supp:fig:doublemicro} gives the differential offset against $\sigma$ for every family. At the loosest total-intensity bound, it is $0.11^{\circ}$ (two components; $0.05^{\circ}$--$0.25^{\circ}$ over $f_{\star}$ and $M$), $0.15^{\circ}$ (gradient), $0.93^{\circ}$ (tangled, $p_{\mathrm{obs}}/p_{\mathrm{loc}} = 0.2$),
$1.4^{\circ}$ (steep gradient) and $4.7^{\circ}$ (tangled, $p_{\mathrm{obs}}/p_{\mathrm{loc}} = 0.03$). At the tightest polarized-flux bound it reaches $3.4^{\circ}$ to $30^{\circ}$. A structured Faraday
screen across the source adds a further static term through the per-image $\lambda^{2}$ fit: $0.12^{\circ}$ to $0.36^{\circ}$ for a gradient of $30$~rad\,m$^{-2}$ per $\sigma$ and $0.6^{\circ}$ to $3.8^{\circ}$
for a gradient of $100$~rad\,m$^{-2}$ per $\sigma$, over $2$ to $8$~GHz.

\subsection{Nuisance budget for CLASS B1152+199 and its signal degeneracy}
\label{supp:sec:doublebudget}

\begin{figure*}[!htbp]
\centering
\includegraphics[width=0.9\textwidth]{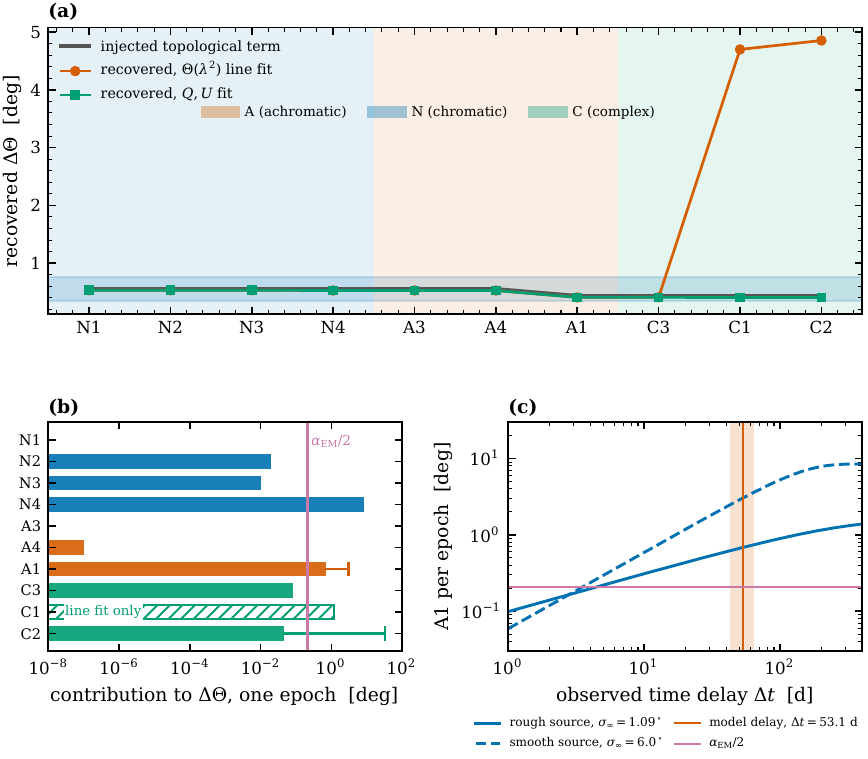}
\caption{Nuisance model of CLASS~B$1152+199$. (a) Closure test: the terms of Table~\ref{supp:tab:nuis} are switched on cumulatively in a forward model with the 2012 component structure and an injected topological term.
The recovered $\Delta\Theta$ for a line fit and for a $Q$, $U$ fit are compared with the injected value (grey), with the band of $\pm\aem/2$. (b) Budget for one epoch after the $Q$, $U$ fit where the open bar is the line-fit bias of C1, which the $Q$, $U$ fit removes, and the whiskers on A1 and C2 extend to
the smooth source benchmark and to the upper end of the microlensing range. (c) A1 per epoch against the observed delay for the two source benchmarks (the band is the $20\%$ range of the model delay).}
\label{supp:fig:doublebudget}
\end{figure*}

The nuisance budget of one epoch with every term evaluated as per the model in Section~\ref{supp:sec:nuis} is given in Figure~\ref{supp:fig:doublebudget}. A closure test on the forward model of
Eq.~(\ref{supp:eq:forward}) with the 2012 component structure, at a signal-to-noise ratio high enough to isolate biases (Fig.~\ref{supp:fig:doublebudget}a), switches the terms of
Table~\ref{supp:tab:nuis} on cumulatively. Every chromatic and achromatic term is recovered by both a line fit and a $Q$, $U$ fit, while Faraday complexity drives
the line fit about $4.4^{\circ}$ above the truth ($4.26^{\circ}$ for C1 alone, Sec.~\ref{supp:sec:C}) and leaves the $Q$, $U$ fit unaffected. Each achromatic term
is injected as one random realization of its amplitude, so the injected value moves with them. After the $Q$, $U$ fit the dominant per-epoch term is N4,
$8.2^{\circ}$ for the adopted prior (Table~\ref{supp:tab:faraday}), followed by A1, $0.68^{\circ}$ to $3.04^{\circ}$; C3, N2 and N3 contribute $0.08^{\circ}$ or less,
A3 and A4 nothing measurable, and A2 is not a term of a contrast formed at one epoch. The only static term is C2, $0.05^{\circ}$ to $33^{\circ}$ over the allowed
sizes, structures, stellar fractions and masses (Table~\ref{supp:tab:micro}). At the lower end of C2 the total is $8.22^{\circ}$ for one epoch, $3.69^{\circ}$ for the
five 2022 epochs, whose A1 terms are correlated at the 20-day spacing, and $0.82^{\circ}$ for one hundred epochs at the same spacin. At the upper end, the static
microlensing offset dominates for any number of epochs.

\begin{figure*}[!htbp]
\centering
\includegraphics[width=0.5\textwidth]{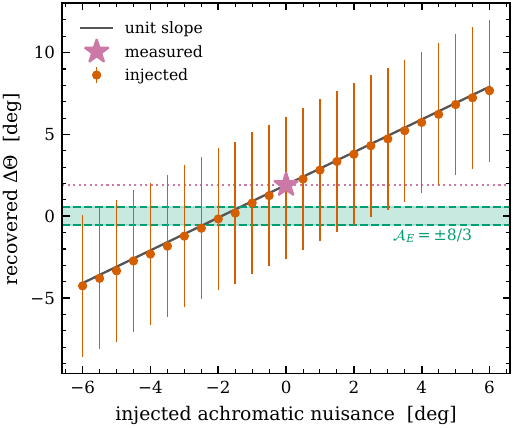}
\caption{The degeneracy on real data: $\Delta\Theta$ recovered from the six-epoch combination of CLASS~B$1152+199$ after an achromatic offset is added to every epoch, with no string whose slope is $1.003$. The star marks the measured value and the band is $\pm\Delta\Theta_{\mathrm{topo}}$ for $\mathcal{A}_{E} = 8/3$.}
\label{supp:fig:degeneracy}
\end{figure*}

An achromatic offset added to every epoch, with no string, and propagated through the complete six-epoch combination is recovered with slope $1.003$ (Fig.~\ref{supp:fig:degeneracy}). The channel-level joint pipeline applied to a simulated B$1152+199$ (between $2$ to $8$~GHz in $300$ channels and five epochs), gives a slope of $1.01\pm0.11$ for a static offset and $1.06\pm0.11$ for an injected string, with
calibrated errors (rms pull $1.07$). The measured $+1.92^{\circ}$ equals $9.2$ quanta. A two-image measurement can neither support nor refute its attribution to a string, and more epochs, wider bands and better precision reduce the error but not the degeneracy.

If a string threads the loop with $|n| = 1$, Eq.~(\ref{supp:eq:enbound}) with $U_{95} = 9.60^{\circ}$ gives
\begin{equation}
\left|\mathcal{A}_{E}\right| < 45.9\qquad\left(b_{\max} = 0\right),
\label{supp:eq:doublebound}
\end{equation}
with a range of $38.8$ to $46.4$ over the Faraday priors. Allowing for microlensing with $b_{\max}$ equal to $1.96$ times the rms offset at the largest total-intensity lower bound ($\sigma\ge0.341$~pc), the bound becomes $47.0$ (two components),
$47.4$ (gradient), $54.7$ (tangled, $p_{\mathrm{obs}}/p_{\mathrm{loc}} = 0.2$), $59.3$ (steep gradient) and $90.1$ (tangled, $p_{\mathrm{obs}}/p_{\mathrm{loc}} = 0.03$). At the smallest total-intensity lower bound ($\sigma\ge0.022$~pc) it is $61$ to
$269$. The largest KSVZ-type and DFSZ-type values~\cite{Agrawal:2017cmd} are within reach only for small microlensing offsets, and the DFSZ value lies a factor of $17$ below the present limit. The system is threaded with probability
$1.56\times10^{-4}\left(\xi/100\right)$. For a sample of $N$ such doubles to contain three threaded systems on average requires $\xi\ge1.9\times10^{6}/N$, i.e.\ $\xi\ge19$ even for $N = 10^{5}$. If Eq.~(\ref{supp:eq:rad})
holds, rotations at the conditional bound are then already excluded by the radiation argument. Together with the degeneracy, this defines what doubly imaged systems can do: they bound $\mathcal{A}_{E}$ conditionally and
validate the estimator, but they \emph{cannot establish a topological origin for} $\mathcal{A}_E$. With three or more image,s the offsets of the images and a string are no longer described by one number, and Sec.~\ref{supp:sec:quant}
shows how the pattern of offsets separates them.

\section{The quantization test and the population likelihood}
\label{supp:sec:quant}

A system with $n_{\mathrm{img}}\ge3$ images supplies more contrasts than a string has parameters.
Section~\ref{supp:sec:patterns} determines which partitions of the images a string can produce, how probable each is, and
how well one system separates a string from achromatic offsets. Section~\ref{supp:sec:poplike} combines systems through the
common quantum and formulates the population likelihood with which a survey, which does not know which of its targets are
threaded, claims a detection or sets a limit.

\subsection{Winding patterns and the single-system test}
\label{supp:sec:patterns}
\label{supp:sec:single}

Within one system, the mean source angle and the calibration error of Eq.~(\ref{supp:eq:theta0}), and the source angle once
the images are aligned in emission time, are common to all images which we collect in a common angle $c$. With
$n_{i} = s\,w_{i}$, the zero-wavelength angle of image $i$ is then $\Theta_{0,i} = c + s\,w_{i}\,q + b_{i} + \epsilon_{i}$, where
$\epsilon_{i}$ is the error of the fitted intrinsic angle, taken Gaussian with a common variance $\sigma^{2}$ in this section, and
the offsets $b_{i}$ are the nuisances against which the test is constructed. Without offsets there are $n_{\mathrm{img}}$ data and
two continuous parameters, $c$ and $q$, which leaves $N_{\mathrm{exc}} = n_{\mathrm{img}} - 2$ excess constraints whereas a double has none.

\begin{figure*}[t]
\centering
\includegraphics[width=0.8\textwidth]{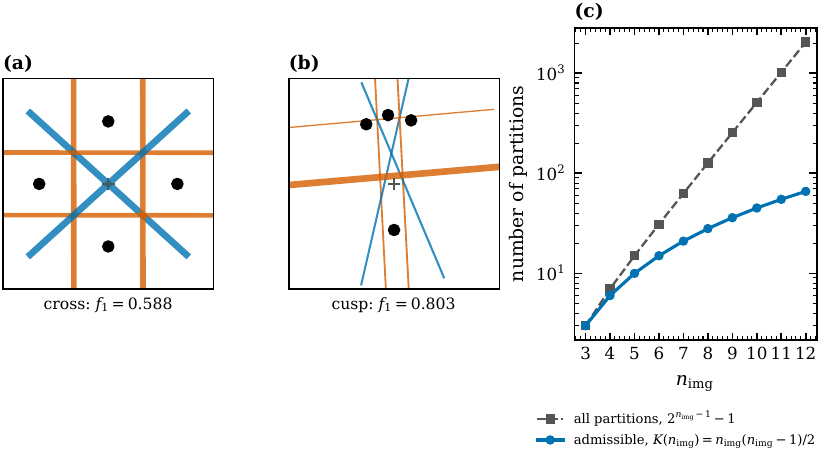}
\caption{Winding patterns of a straight string. (a) Cross quad and (b) cusp quad: image positions and a representative
separating line for each admissible partition, with line width proportional to the weight $\pi_{k}$ of Eq.~(\ref{supp:eq:crofton}).
(c) Number of admissible partitions $K\left(n_{\mathrm{img}}\right)$, Eq.~(\ref{supp:eq:cover}), and of all partitions, against
$n_{\mathrm{img}}$.}
\label{supp:fig:patterns}
\end{figure*}

A straight line produces only linearly separable partitions of the image positions. For $n_{\mathrm{img}}$ points in general
position in the plane, Cover's function-counting theorem~\cite{Cover:1965} gives
$2\sum_{m=0}^{2}\binom{n_{\mathrm{img}}-1}{m} = n_{\mathrm{img}}^{2} - n_{\mathrm{img}} + 2$ linearly separable labeling. Removing
the two labeling that put every image on one side, and identifying each labeling with its complement, leaves
\begin{equation}
K\left(n_{\mathrm{img}}\right) = \frac{n_{\mathrm{img}}\left(n_{\mathrm{img}} - 1\right)}{2}
\quad\text{out of}\quad 2^{\,n_{\mathrm{img}}-1} - 1
\label{supp:eq:cover}
\end{equation}
partitions that a string can produce. Four images in convex position admit six of the seven: the partition that pairs the
diagonals of the quadrilateral cannot be produced by a line. An image inside the convex hull of the others can never be
isolated. Partitions outside the admissible set are excluded from every statistic below; for eight images $28$ of $127$
remain (Fig.~\ref{supp:fig:patterns}).

We treat the string as a random line, isotropic and uniformly located. With lines parametrized by their direction $\phi$ and
their distance from an origin, the invariant measure is uniform in both, and the measure of the lines that meet a convex set
equals its perimeter $\mathcal{P}$~\cite{Santalo:1976}. For each direction, all offsets that fall between two consecutive
projections of the images produce the same partition, so the probability of partition $k$, given that the string crosses the
system, is
\begin{equation}
\pi_{k} = \frac{1}{\mathcal{P}}\int_{0}^{\pi}g_{k}(\phi)\,d\phi ,
\label{supp:eq:crofton}
\end{equation}
with $g_{k}(\phi)$ the width of the projected gap that produces partition $k$. We denote by $f_{1}$ the total probability of the
partitions that isolate a single image. For images at the vertices of a convex polygon, a line isolates vertex $i$ exactly when it
crosses both edges adjacent to it, $e_{i-1}$ and $e_{i}$; the measure of these lines is $e_{i-1} + e_{i} - d_{i}$, with $d_{i}$ the
diagonal that joins the far ends of the two edges~\cite{Santalo:1976}. Summing over vertices,
\begin{equation}
f_{1} = 2 - \frac{1}{\mathcal{P}}\sum_{i}d_{i} ,
\label{supp:eq:f1}
\end{equation}
which for a regular ring of $n_{\mathrm{img}}$ images is $f_{1} = 2 - 2\cos\left(\pi/n_{\mathrm{img}}\right)$: $0.586$, $0.382$, $0.268$
and $0.152$ for four, five, six and eight images. An image inside the hull does not change $f_{1}$, since it cannot be
isolated. For the cross, fold and cusp quads of Fig.~\ref{supp:fig:patterns}, Eq.~(\ref{supp:eq:f1}) gives $0.588$, $0.603$ and
$0.803$; in a cusp configuration the image opposite the cusp alone carries $0.655$.

Profiling over $c$, $q$ and the labels leaves the within-group sum of squares of the best admissible partition,
\begin{equation}
S = \frac{1}{\sigma^{2}}\min_{k\in\mathcal{K}}\sum_{g = 0,1}\ \sum_{i\in G_{g}^{k}}\left(\Theta_{0,i} - \overline{\Theta}_{G_{g}^{k}}\right)^{2},
\label{supp:eq:S}
\end{equation}
where $\mathcal{K}$ is the admissible set and $G_{0}^{k}$, $G_{1}^{k}$ are the two groups of partition $k$. For a string with
$q\gg\sigma$, $S$ follows a $\chi^{2}$ distribution with $N_{\mathrm{exc}}$ degrees of freedom, and small values of $S$ are
string-like. We measure how well $S$ separates a string from a nuisance by the area under the receiver-operating curve (AUC),
the probability that a random nuisance realization scores as less string-like than a random string realization; $\mathrm{AUC} =
0.5$ means no separation. Two classes of achromatic offset are considered: per-image scatter, in which every image receives an
independent offset of rms $\sigma_{a}$, and one anomalous image, offset by an amount of the order of the quantum.

\begin{figure*}[t]
\centering
\includegraphics[width=0.86\textwidth]{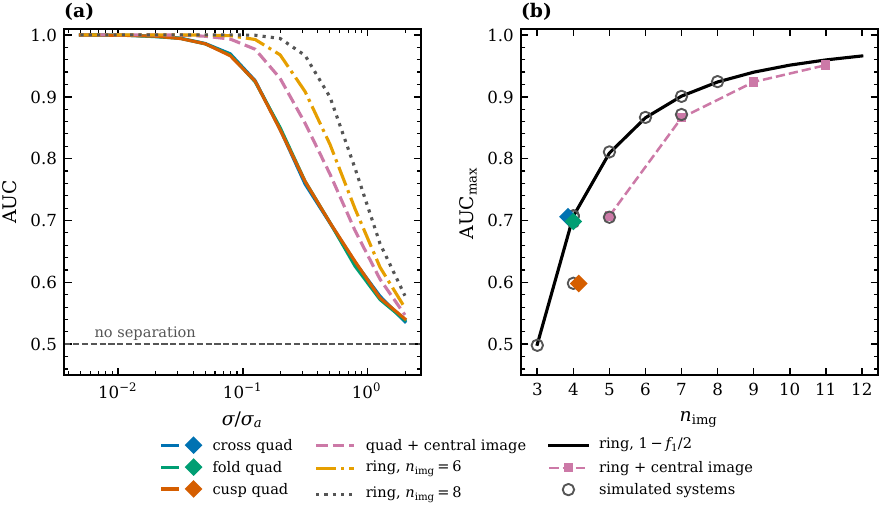}
\caption{One system against achromatic offsets, with the Crofton weights and the geometric veto. (a) AUC against per-image scatter
as a function of $\sigma/\sigma_{a}$ for the cross, fold and cusp quads, a quad with a central image and rings of six and eight
images; Eq.~(\ref{supp:eq:scaling}) gives the behaviour at small $\sigma/\sigma_{a}$. (b) Ceiling $\mathrm{AUC}_{\max}$ against one
anomalous image, Eq.~(\ref{supp:eq:ceiling}), as a function of $n_{\mathrm{img}}$ for rings with and without a central image and for
the three quads; markers are simulated systems.}
\label{supp:fig:single}
\label{supp:fig:ceiling}
\end{figure*}

Against per-image scatter the separation improves without limit as the precision improves. Under scatter, $S$ is
$\left(\sigma_{a}/\sigma\right)^{2}$ times a variable whose density near zero behaves as $y^{N_{\mathrm{exc}}/2-1}$, so that
\begin{equation}
1 - \mathrm{AUC}\propto\left(\frac{\sigma}{\sigma_{a}}\right)^{n_{\mathrm{img}}-2} ,
\label{supp:eq:scaling}
\end{equation}
and each additional image adds one power of $\sigma/\sigma_{a}$. At $\sigma/\sigma_{a} = 0.1$ the AUC is $0.950$ for a cross quad
($0.941$ without the geometric veto), $0.986$ for a quad with a central image, $0.996$ for six images and $0.9997$ for eight
(Fig.~\ref{supp:fig:single}a).

Against one anomalous image the separation has a ceiling. An anomalous image on the hull produces exactly the data of a string
that isolates that image: the statistic of Eq.~(\ref{supp:eq:S}) accepts both, and a variant without the single-image partitions
rejects both. Hence
\begin{equation}
\mathrm{AUC}_{\max} = \max\left[1 - \frac{f_{1}}{2},\ 1 - \frac{h}{2}\right],
\label{supp:eq:ceiling}
\end{equation}
with $h$, the fraction of images on the hull: $0.706$ for a cross quad, $0.698$ for a fold, $0.598$ for a cusp, and $0.866$ and
$0.924$ for rings of six and eight images, in agreement with simulated systems (Fig.~\ref{supp:fig:single}b). The ceiling does
not depend on the precision: one quad cannot distinguish a string that isolates an image from an offset of that image.

\subsection{The common quantum and the population likelihood}
\label{supp:sec:poplike}
\label{supp:sec:stack}

\begin{figure}[t]
\centering
\includegraphics[width=0.5\textwidth]{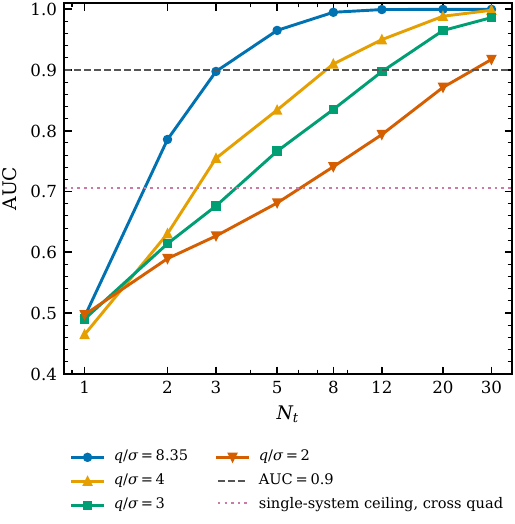}
\caption{AUC against one anomalous image per system for cross quads combined through a common quantum, Eq.~(\ref{supp:eq:stack}),
as a function of the number $N_{t}$ of threaded systems, for $q/\sigma = 2$, $3$, $4$ and $8.35$. The dotted line is the
single-system ceiling of a cross quad, $0.706$.}
\label{supp:fig:stack}
\end{figure}

The anomaly coefficient is a property of the particle, so every string of one species produces the same $|q|$, whereas the
offsets of different systems are independent. For a trial quantum, system $j$ contributes
$S_{j}(q) = \sigma^{-2}\min_{k,s,c}\sum_{i}\left(\Theta_{0,i} - c - s\,q\,w_{i}^{k}\right)^{2}$, with $w_{i}^{k}$ the labels of
partition $k$, and $N_{t}$ threaded systems are combined in
\begin{equation}
T_{\mathrm{common}} = \min_{q}\sum_{j=1}^{N_{t}}S_{j}(q),
\label{supp:eq:stack}
\end{equation}
with $N_{t}\left(n_{\mathrm{img}} - 1\right) - 1$ excess constraints. A common quantum removes the ceiling of
Eq.~(\ref{supp:eq:ceiling}) (Fig.~\ref{supp:fig:stack}): for cross quads with one anomalous image each, an AUC of $0.9$ requires
about $3$ threaded systems at $q/\sigma = 8.35$, $8$ at $q/\sigma = 4$, $12$ at $3$ and $26$ at $2$. These numbers assume that the
threaded systems are known. A survey does not know them, and the likelihood below treats every target as threaded with
probability $p_{j}$.

Let $d_{j}$ be the contrast vector of target $j$ (Sec.~\ref{supp:sec:observable}), $p_{j}(\xi)$ its threading probability
[Eqs.~(\ref{supp:eq:pright}) and (\ref{supp:eq:betaeff})], $f_{0j}\left(d_{j}|\eta\right)$ the density of its data without a string
and $f_{1j}\left(d_{j}|q,\eta\right)$ with one, where $\eta$ denotes the parameters of the nuisance population. Every target of the
survey enters, threaded or not:
\begin{equation}
\ln\mathcal{L}(q,\xi,\eta) = \sum_{j=1}^{N}\ln f_{0j}\left(d_{j}|\eta\right) + \sum_{j=1}^{N}\ln\left\{1 + p_{j}(\xi)\left[r_{j}(q) - 1\right]\right\},
\label{supp:eq:lnL}
\end{equation}
with $r_{j} = f_{1j}/f_{0j}$. No target is selected on its polarization data, so no selection correction enters, and a common
$q$ describes one string species. For a quad, $d = B\,\Theta_{0}$ with $B$ the $3\times4$ matrix that subtracts the reference
image, and the covariance $B\,C_{\Theta}B^{\mathsf{T}}$ keeps the noise shared through that image:
\begin{equation}
\Sigma(t) = \frac{C_{3}}{t} + \mathcal{N}\left(\sigma_{b}\right),\qquad
\sigma_{b,i}^{2} = \sigma_{\mathrm{static},i}^{2} + \frac{\tau_{\mathrm{F}}^{2}}{N_{\mathrm{ep}}} + \sigma_{a}^{2},
\label{supp:eq:Sigma}
\end{equation}
where $C_{3}$ is the statistical covariance of the three contrasts for one hour per band per epoch, $t$ the hours per band per epoch,
$N_{\mathrm{ep}}$ the number of epochs, $\mathcal{N}\left(\sigma_{b}\right) = B\,\mathrm{diag}\left(\sigma_{b}^{2}\right)B^{\mathsf{T}}$ the
covariance of the contrasts induced by independent per-image offsets of rms $\sigma_{b,i}$, $\sigma_{\mathrm{static},i}$ the static
floor of image $i$ (A2 and microlensing for a stated scenario), $\tau_{\mathrm{F}}$ a within-epoch Faraday width and $\sigma_{a}$ a per-image
achromatic residual of the population. By Eq.~(\ref{supp:eq:obs}), a string with admissible partition $k$ and sense $s$ shifts the
mean of $d$ by $s\,q\,T_{k}$. With $u_{k} = d^{\mathsf{T}}\Sigma^{-1}T_{k}$ and $c_{k} = T_{k}^{\mathsf{T}}\Sigma^{-1}T_{k}$, the ratio for
Gaussian offsets is
\begin{equation}
r_{G}(q) = \sum_{k}\pi_{k}\,e^{-q^{2}c_{k}/2}\cosh\left(q\,u_{k}\right),
\label{supp:eq:rG}
\end{equation}
which carries the weights of Eq.~(\ref{supp:eq:crofton}), the veto and both senses. A fraction $f_{\mathrm{out}}$ of targets has one
anomalous image, offset by $b$ with $|b|$ log-uniform between $0.03^{\circ}$ and $10^{\circ}$; $O_{j}$ denotes the corresponding ratio
of densities, averaged over the image and over $b$. The per-target likelihood is
\begin{equation}
\frac{L_{j}}{g_{j}} = \left(1 - f_{\mathrm{out}}\right)\left[1 - p_{j} + p_{j}\,r_{G,j}(q)\right] + f_{\mathrm{out}}\,O_{j},
\label{supp:eq:Lj}
\end{equation}
with $g_{j}$ the Gaussian density of the data under $\Sigma$. A target whose data are better described by an anomalous image
than by a string therefore contributes little to the string term. The nuisance population is
$\eta = \left(\sigma_{a}, f_{\mathrm{out}}\right)$.

The discovery statistic compares a network with none,
\begin{equation}
T_{0} = 2\left[\max_{q,\xi,\eta}\ln\mathcal{L}(q,\xi,\eta) - \max_{\eta}\ln\mathcal{L}(\cdot, 0, \eta)\right],
\label{supp:eq:T0}
\end{equation}
maximized over $37$ values of $\mathcal{A}_{E}$ from $0.05$ to $30$ and $28$ values of $\xi$ from $1$ to $10^{4.5}$, so that the
search over quantum and density is part of the statistic; its threshold is set on simulated string-free surveys
(Sec.~\ref{supp:sec:radiation}). A point $(q,\xi)$ is excluded at $95\%$ confidence when
\begin{equation}
t(q,\xi) = 2\left[\max_{q',\xi',\eta}\ln\mathcal{L} - \max_{\eta}\ln\mathcal{L}(q,\xi,\eta)\right]
\label{supp:eq:tFC}
\end{equation}
exceeds its $95\%$ quantile under $(q,\xi)$~\cite{Feldman:1998}. Without false candidates, and with every threaded target
decisive, Eq.~(\ref{supp:eq:lnL}) reduces to the Poisson likelihood of zero events with mean $Np\,\varepsilon$, and the exclusion to
$Np\,\varepsilon\ge3.09$. Real surveys are not in this limit, because a per-target threshold passes unthreaded targets at a
finite rate; all survey results are therefore computed with the full likelihood at the operating point of
Sec.~\ref{supp:sec:radiation}.

The null hypothesis is composite because $\eta$ is unknown, and the nuisance population is profiled over a continuum. A discrete set
of populations does not suffice: a true population between two of its members is misfitted and the misfit is absorbed by the string
term (for a residual $\sigma_{a} = 0.025^{\circ}$ between two members, string-free surveys reach $T_{0}\sim10^{4}$).
Equation~(\ref{supp:eq:Lj}) is linear in $f_{\mathrm{out}}$, so its logarithm is concave in $f_{\mathrm{out}}$, which is profiled exactly
on $\left[0, 0.3\right]$ at every $\sigma_{a}$; $\sigma_{a}^{2}$ is profiled on a lattice of step $2\times10^{-5}~\mathrm{deg}^{2}$ from zero
to $0.016~\mathrm{deg}^{2}$, and for the alternative on the values below the null optimum, since a string adds variance. Each target enters
Eq.~(\ref{supp:eq:lnL}) with its own covariance and outlier term. A candidate is a target whose posterior probability of being threaded,
at the best fit of Eq.~(\ref{supp:eq:T0}), exceeds $0.5$; the selection efficiency is the fraction of threaded targets that are candidates,
and false candidates are unthreaded targets that are candidates. Candidates describe the composition of a detection
(Fig.~\ref{supp:fig:population}b) and do not enter $T_{0}$.

\section{The quadruply imaged system CLASS B1608+656 and quad surveys}
\label{supp:sec:quad}

\subsection{System data and geometry}
\label{supp:sec:quadsystem}

Five criteria were applied to the quadruply imaged radio sources, generalizing those that single out B$1152+199$ among doubles: (i) Published image astrometry; (ii) Every independent time delay measured to better than $2$~d; (iii) Known redshifts and a largest image separation above $0.5''$; (iv) Polarimetry in at least three bands with more than $1\%$ polarization in every image; (v) A measured RM for every image. Quads selected at optical wavelengths have precise delays but radio-quiet sources, while radio-loud quads with polarimetry lack delays. CLASS~B$1608+656$ is the only system with measured delays and any polarimetry: it passes criteria (i) to (iii), does not meet (iv), and meets (v) only formally, as described below.

\begin{figure*}[!htbp]
\centering
\includegraphics[width=0.6\textwidth]{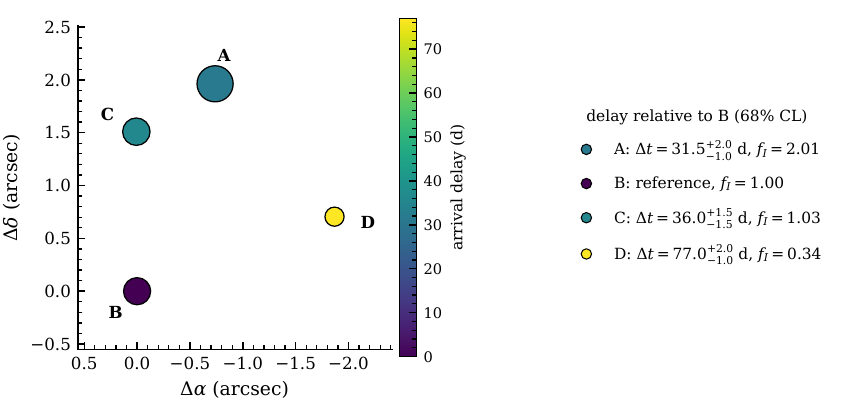}
\caption{CLASS~B$1608+656$. Image configuration, offsets from image $B$; each marker area scales with the flux ratio and colour with the arrival delay.}
\label{supp:fig:quadimage}
\end{figure*}

Its four images are copies of the core of a radio galaxy at $z_{s} = 1.394$, lensed by a pair of galaxies at $z_{l} = 0.6304$~\cite{Myers:1995,Fassnacht:1996}. Relative to image $B$, the positions are $A\,(-0.738, +1.962)''$,
$C\,(+0.007, +1.509)''$ and $D\,(-1.868, +0.705)''$; the delays are $31.5^{+2.0}_{-1.0}$, $36.0\pm1.5$ and $77.0^{+2.0}_{-1.0}$~d; the flux ratios are $2.006$, $1.028$ and $0.342$, with $S_{B} = 11.6$~mJy at
 $8.5$~GHz~\cite{Fassnacht:2002} shown in Fig.~\ref{supp:fig:quadimage}. The largest separation is $2.10''$ and the closest pair, $A$--$C$, is $0.87''$ apart. A single epoch of VLA polarimetry at $4.9$ to $22.5$~GHz~\cite{Mitra:2012} gives polarized fractions, combined over bands, of $0.61\pm0.30\%$, $0.82\pm0.43\%$ and $1.13\pm0.52\%$ for $A$, $B$ and $C$, and RMs of $-976\pm274$, $-69\pm248$, $-167\pm180$ and $-42\pm147$~rad\,m$^{-2}$ for $A$, $B$, $C$ and $D$\footnote{These RMs are the per-image Faraday screens used to generate the simulated data of Sec.~\ref{supp:sec:quadsingle}; on those data, RM synthesis supplies the starting values of the joint fit, which then fits an RM for every image and epoch. They are not treated as measured RMs: the method that produced them, weighted least squares at frequencies without $n\pi$ ambiguity, differs by about $10^{3}$~rad\,m$^{-2}$ from the RMs of JVAS~B1422$+$231 measured in Ref.~\cite{Biggs:2023}, and the three methods of Ref.~\cite{Mitra:2012} give values for B$1608+656$ that differ by up to $10^{4}$~rad\,m$^{-2}$. Generating the data with either alternative set changes $\mathcal{A}_{E,95}$ by about $3\%$ (Sec.~\ref{supp:sec:followup}).}. The polarization of $D$ is not constrained: its fractions carry uncertainties of $18\%$ to $180\%$ in the four bands, so its RM rests on the angles of an undetected polarization, and only the RM of $A$ differs from zero by more than one standard error. Combined over $A$, $B$ and $C$ the fraction is $0.76\pm0.22\%$ and rises with frequency; a Burn law, $p(\lambda) = p_{\max}\exp\left(-2\sigma_{\mathrm{RM}}^{2}\lambda^{4}\right)$, gives $p_{\max} = 2.06\pm0.66\%$ and
$\sigma_{\mathrm{RM}} = 589\pm160$~rad\,m$^{-2}$, is preferred to a constant at $1.9\sigma$ and is adopted as the realistic model; it predicts less than $0.03\%$ below $6$~GHz and $1.2$ to $2.0\%$ from $10$-$18$~GHz.

\begin{figure*}[!htbp]
\centering
\includegraphics[width=0.8\textwidth]{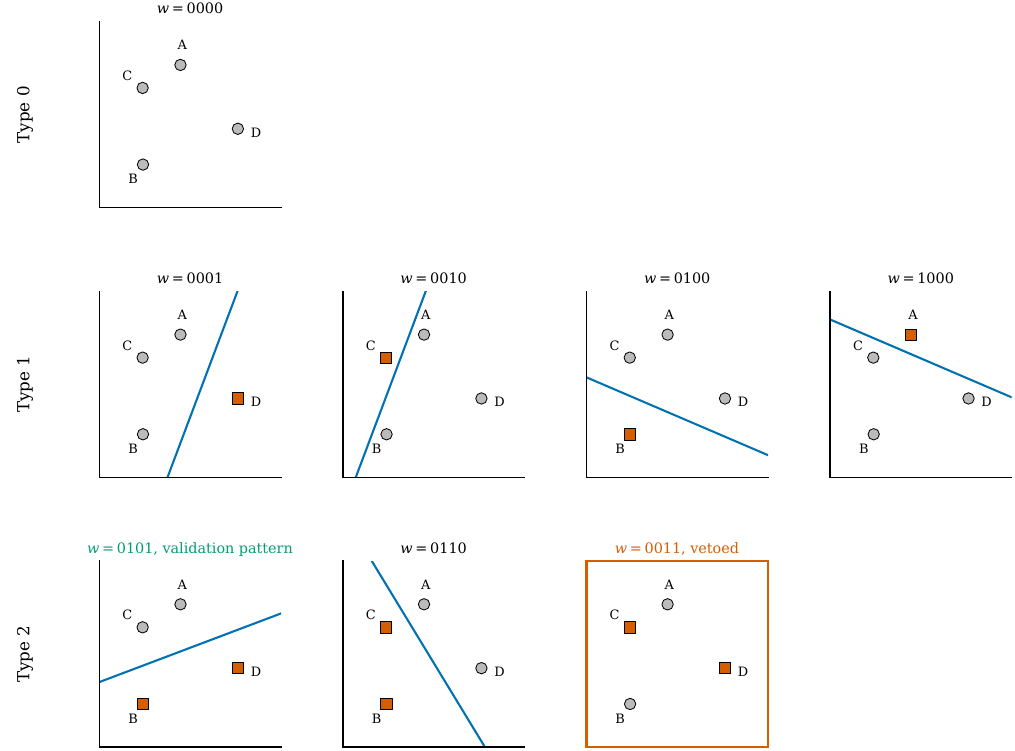}
\caption{The winding partitions of the four images of CLASS~B$1608+656$; the partition that pairs the
diagonals of the hull is vetoed and the $w=0101$ partition is the validation partition.}
\label{supp:fig:quadwinding}
\end{figure*}

The convex hull has the cyclic order $B$--$D$--$A$--$C$ and perimeter $6.068''$, so that Eqs.~(\ref{supp:eq:pright}) and (\ref{supp:eq:betaeff}) give $\beta_{\mathrm{eff}} = 3.034''$ and $p = 3.03\times10^{-6}\,\xi$. The partition $\left\{AB\right\}|\left\{CD\right\}$ pairs the diagonals of the hull and is vetoed (Crofton measure zero). Labelling each partition by its winding labels $w_{A}w_{B}w_{C}w_{D}$, the shares $\pi_{k}$ of Eq.~(\ref{supp:eq:crofton}) of the six admissible partitions (Fig.~\ref{supp:fig:quadwinding}) are
\begin{equation}
\begin{aligned}
&\pi(0001) = 0.262,\quad \pi(0010) = 0.047,\\
&\pi(0100) = 0.242,\quad \pi(1000) = 0.086,\\
&\pi(0101) = 0.209,\quad \pi(0110) = 0.154 .
\end{aligned}
\label{supp:eq:shares}
\end{equation}

\subsection{Joint model and statistics}
\label{supp:sec:quadmodel}

All four images are fitted simultaneously in $Q$ and $U$ with Eq.~(\ref{supp:eq:forward}). The source angle $\Theta_{\mathrm{src}}(\tau)$ is a piecewise-linear function of emission time shared by the images (the delay alignment of Sec.~\ref{supp:sec:A}). A chromatic run of the source angle, a smooth function of $\ln\left(\nu/\nu_{0}\right)$ that vanishes at the reference frequency $\nu_{0}$, is also shared, because a constant in $\ln\nu$ is the signal; and each image has its own $\mathrm{RM}_{i}$, per-epoch $\delta\mathrm{RM}_{ie}$, depolarization width $\sigma_{\mathrm{RM},i}$ and polarized spectral index. With $\bm{d}$ the vector of the zero-wavelength contrasts of $A$, $C$ and $D$ with $B$ (Sec.~\ref{supp:sec:observable}) and $\bm{m}$ its mean, three nested models are compared,
$\mathcal{M}_{0}$, without achromatic offsets between images
\begin{equation}
\mathcal{M}_{0}:\quad \bm{m} = \bm{0},    
\label{supp:eq:nested0}
\end{equation}
$\mathcal{M}_{1}$, one amplitude on a fixed admissible pattern
\begin{equation}
\mathcal{M}_{1}^{(k)}:\quad \bm{m} = a\,T_{k},\qquad a\in\mathbb{R},\quad k\in\mathcal{K}\ \text{fixed},
\label{supp:eq:nested1}
\end{equation}
and $\mathcal{M}_{2}$, three free offsets relative to image $B$
\begin{equation}
\mathcal{M}_{2}:\quad \bm{m}\in\mathbb{R}^{3},
\label{supp:eq:nested2}
\end{equation}
with the nesting $\mathcal{M}_{0}\subset\mathcal{M}_{1}^{(k)}\subset\mathcal{M}_{2}$. Here, $T_{k}$ is the template of partition $k$, $a = s\,q$ the signed amplitude and $\mathcal{K}$ the admissible set. Each model is fitted with all other parameters free, which gives $\chi^{2}_{0}$, $\chi^{2}_{1}(k)$ and $\chi^{2}_{2}$, and the statistics are
\begin{equation}
\Delta\chi^{2}_{01}(k) = \chi^{2}_{0} - \chi^{2}_{1}(k),\qquad
\Delta\chi^{2}_{12}(k) = \chi^{2}_{1}(k) - \chi^{2}_{2},\qquad
\Delta\chi^{2}_{02} = \chi^{2}_{0} - \chi^{2}_{2},
\label{supp:eq:dchi}
\end{equation}
with $1$, $2$ and $3$ d.o.f respectively. The step $\mathcal{M}_0\rightarrow\mathcal{M}_1$ with $\Delta\chi^{2}_{01}$ tests for an achromatic residual (detection) and $\mathcal{M}_1\rightarrow\mathcal{M}_2$ with $\Delta\chi^{2}_{12}$ tests whether its pattern is one that a string can produce (compatibility); identification of the pattern is a separate question, addressed by its own probability in Sec.~\ref{supp:sec:quadsingle}. With the per-epoch RM terms in the fit, the null means of the three statistics are $1.02$, $2.02$ and $3.04$, and an injected rotation is recovered with slope $1.000\pm0.007$ and rms pull $0.95$ for every admissible pattern. Detection uses the searched statistic $\max_{k\in\mathcal{K}}\Delta\chi^{2}_{01}(k)$, which includes the sense through the sign of $a$. A fixed-pattern Wilks tail does not apply to this maximum, since $k$ is unidentified at $a = 0$ and every threshold of the searched statistic is calibrated by simulation.

\subsection{Faraday variability: validation, robustness and cost}
\label{supp:sec:quadfaraday}

\begin{figure*}[!htbp]
\centering
\includegraphics[width=\textwidth]{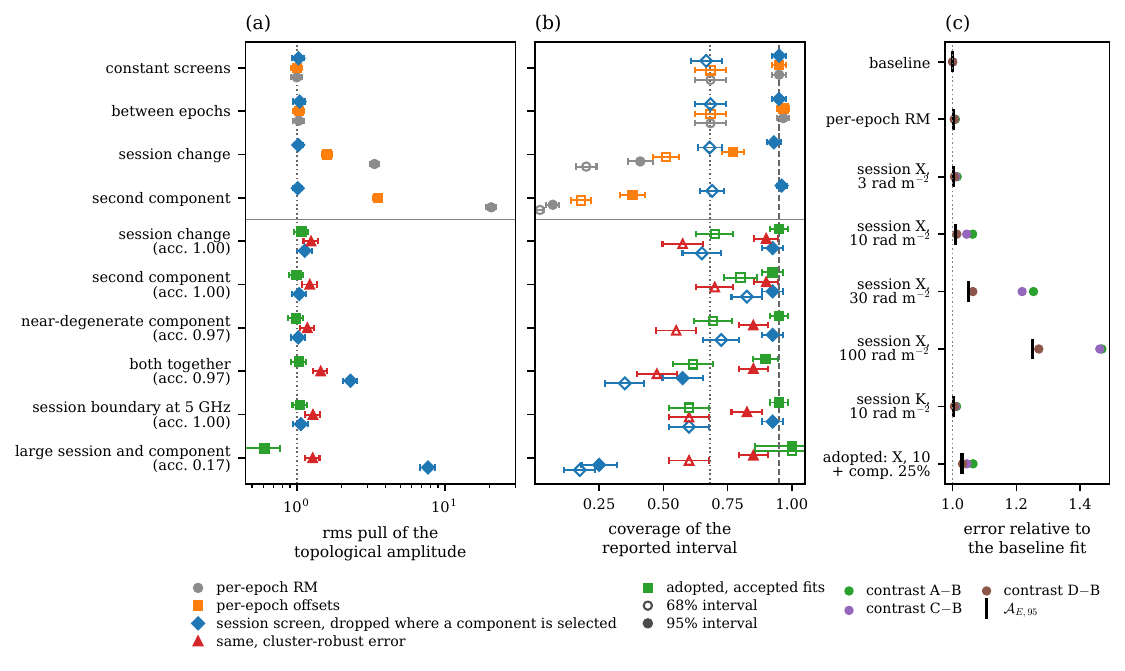}
\caption{Faraday treatment of CLASS~B$1608+656$. (a) Rms pull and (b) $68\%$ (open) and $95\%$ (filled) coverage of the topological amplitude, with binomial errors, for four injected structures and three treatments ($100$ independent simulations each;
$60$ for the first two structures; upper block) and, for structures outside the validated models, on the same simulations analysed with the session screen dropped where a second component is selected (diamonds), the same with the cluster-robust error (triangles),
and the adopted treatment with the session screen kept, accepted fits only (squares; acceptance of the goodness-of-fit rule in parentheses) ($40$ simulations per case; lower block); dotted and dashed lines mark the nominal values. (c) Error of each contrast and of $\mathcal{A}_{E,95}$ on the realistic
schedule relative to the baseline fit, for each set of additional terms; session screens apply to the band named, with the prior width in rad\,m$^{-2}$; the last row is the adopted treatment, with a second component in a quarter of the image-epochs.}
\label{supp:fig:rm}
\end{figure*}

The treatment of Sec.~\ref{supp:sec:N} was validated on independent simulations with $\mathcal{A}_{E} = 1$ on the pattern $\left\{AC\right\}|\left\{BD\right\}$, $12$ epochs, $22$ channels from $2$-$18$~GHz and a fractional noise of $1.5\times10^{-4}$ per channel. The ensemble that calibrates the selection thresholds and the validation ensemble use independent seeds, and every
hyperparameter, selection step and convergence check is repeated in each validation realization. Four structures were injected with: constant screens; changes between epochs of rms
$30$~rad\,m$^{-2}$; in addition a change of rms $10$~rad\,m$^{-2}$ between the sessions below and above $7$~GHz; and the changes between epochs with a second Faraday component of weight $0.15$ at an
offset of rms $150$~rad\,m$^{-2}$. Changes between epochs are absorbed by every treatment. Structure within an epoch destroys the calibration of one RM per image and epoch (rms pull
$3.36\pm0.24$ for the session change, $20.6\pm1.5$ for the second component) and of added per-epoch achromatic offsets ($1.61\pm0.11$, $3.55\pm0.25$), because an achromatic offset cannot absorb a
chromatic error. The adopted treatment is calibrated (Table~\ref{supp:tab:faraday}, Fig.~\ref{supp:fig:rm}a, b).

Robustness was tested with thermal noise ($S$ to $Ku$, $12$ epochs, $4$~h per band per epoch) on structures outside the validated models, $40$ simulations per case, each analysed by every treatment so that the comparisons are paired (Fig.~\ref{supp:fig:rm}, lower block). Dropping the session screen where a second component is selected leaves a session change with a second component unmodeled (pull $2.31\pm0.26$), and placing the session boundary at $7$~GHz when it lies at $5$~GHz gives $4.9$. The adopted procedure therefore takes the boundaries from the observing log, fits a session screen in every image-epoch, selects second components against the model that already contains it, and rejects fits whose reduced $\chi^{2}$ exceeds $1.119$, the 99th percentile of the $80$ validated simulations, whose acceptance therefore holds by construction; a rejected fit reports no measurement, so the rejection enters the coverage and multiplies the detection efficiency. A session change of $30$~rad\,m$^{-2}$ together with a strong second component (weight $0.3$ at $300$~rad\,m$^{-2}$) is not described by the model and is accepted in $17\%$ of the realizations, so that the procedure reports no measurement rather than a wrongly calibrated one. Replacing the Gauss--Newton error by a cluster-robust (sandwich) error with one cluster per image-epoch restores the pull in the two combined cases only by inflating the error by factors of $1.6$ and $5.6$, and under-covers in the validated structures (pulls $1.25$ and $1.23$), because $48$ clusters with local parameters bias the sandwich estimate low and it is not adopted. The resulting pulls, acceptances, bias bound and costs are in Table~\ref{supp:tab:faraday}. On the realistic $X$, $Ku$, $K$ schedule (Fig.~\ref{supp:fig:rm}c) per-epoch RM terms cost $0.3\%$ in $\mathcal{A}_{E,95}$, a session screen $1\%$, $5\%$ and $25\%$ for $\sigma_{\mathrm{s}} = 10$, $30$ and $100$~rad\,m$^{-2}$, and the adopted treatment $3\%$; what the model does not describe is represented by the within-epoch width $\tau_{\mathrm{F}}$ of Eq.~(\ref{supp:eq:Sigma}).

\subsection{Microlensing of the four images}
\label{supp:sec:quadmicro}

The lens consists of two galaxies, and an SIS with external shear does not reproduce the radio flux ratios ($C/B = 1.79$ and $D/B = 0.67$ against the observed $1.03$ and
$0.34$). The microlensing calculation therefore uses two singular isothermal ellipsoids and an external shear, started from the model of Ref.~\cite{Koopmans:2003} as tabulated in
Ref.~\cite{Spingola:2020} and fitted to the VLBA image positions of Ref.~\cite{Spingola:2020} with a tolerance of $0.5$~mas and a Gaussian prior equal to the tabulated error on every parameter. The
fit reproduces the positions ($\chi^{2} = 1.8$ for eight coordinates), moves only the strength and position of the main deflector by more than two tabulated errors, and predicts the flux ratios
$2.08$, $1.04$ and $0.51$ against the observed $2.006$, $1.028$ and $0.342$. It is used only for the local convergence, shear and magnification (Table~\ref{supp:tab:micro}). Tts summed
magnification is $13.6$ against $57.5$ for the single-deflector model, which is retained as a sensitivity test of the floor.

\begin{figure*}[t]
\centering
\includegraphics[width=0.92\textwidth]{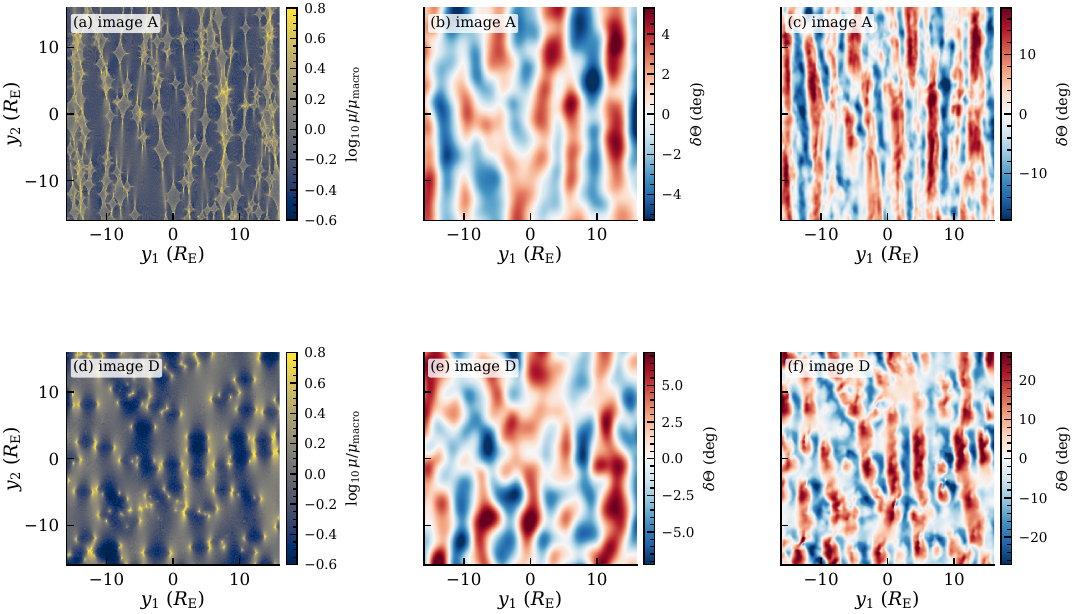}
\caption{Stokes-map microlensing of CLASS~B$1608+656$ with the two-deflector macro-model, for image $A$ (top row) and image $D$ (bottom row) at $f_{\star} = 0.2$ and $M = 0.3\,M_{\odot}$ respectively. (a), (d) Magnification relative to the macro-model, $\log_{10}\left(\mu/\mu_{\mathrm{macro}}\right)$, against the source-plane position in units of $R_{E}$. (b), (e) Offset $\delta\Theta$ of Eq.~(\ref{supp:eq:stokesmap}) against the position of the source on the map for column~2, $\sigma = $ $1\,R_{E}$; (c), (f) the same for column~3, $\sigma = $ $1.25\,R_{E}$]. The rms of each offset map over source positions is the offset of the image and it is larger for $D$, whose convergence and shear are the highest.}
\label{supp:fig:stokesmaps}
\end{figure*}

Sixty-four magnification maps were generated ($f_{\star} = 0.1$, $0.2$ and $0.3$; widths $48$ and $192\,R_{E}$) and the calculation of Sec.~\ref{supp:sec:C} applied with the same families and conventions as for B$1152+199$ (Table~\ref{supp:tab:micro}, Fig.~\ref{supp:fig:stokesmaps}). The largest offsets occur at image $D$, whose convergence and shear are the highest. A structured Faraday screen across the source adds $0.07^{\circ}$ to $0.56^{\circ}$ for sources of $1$ to $4\,R_{E}$ at $8$-$26$~GHz. The calculation is converged: on $40$ independent star fields per image at a minimum ($B$) and a saddle ($C$) image the rms offset scatters by $23$--$28\%$ between fields, which is why every result is averaged over fields. On a fixed field, the ray density and the pixel size change it by at most $1.5\%$, a map of twice the width changes the mean by $3\%$, the margin of the star field by $\pm6\%$ (taken as a systematic), and a Salpeter mass function~\cite{Salpeter:1955} at the same mean mass by factors of $1.02$--$1.22$. The lower size bounds of Table~\ref{supp:tab:micro} follow from Eq.~(\ref{supp:eq:tb}) with the total flux density of the four images, $49.7$~mJy at $8.5$~GHz~\cite{Fassnacht:2002}, and the summed magnification of the two-deflector model. The polarized flux alone bounds only a compact polarized sub-component. At $1.65$~GHz the images were observed with the Very Long Baseline Array (VLBA) at a resolution of $5.3\times4.8$~mas~\cite{Spingola:2020}: $B$, $C$ and $D$ are unresolved and $A$ shows possible extended structure. If the de-convolved size of an unresolved image is below half the beam, the source width is at most $1.5$, $3.3$, $3.1$ and $6.5$~pc for $A$, $B$, $C$ and $D$ along the most stretched direction of each image and about $9$~pc along the other. At that frequency the total-flux lower bound, $\sigma\ge1.0$~pc for $T_{b} = 4.1\times10^{10}$~K and $\delta = 1$, is consistent with these upper bounds. The figure of $0.08$~pc quoted for this source in Ref.~\cite{Spingola:2020} is the precision of the reconstructed source centroid ($9~\mu$as), a localization rather than a size, and is not used as a size bound. Since neither the size nor the order of the polarized region is measured, the reach is given for named scenarios and as a function of size.

\subsection{Nuisance budget and single-system forecast}
\label{supp:sec:quadsingle}

\begin{figure*}[t]
\centering
\includegraphics[width=\textwidth]{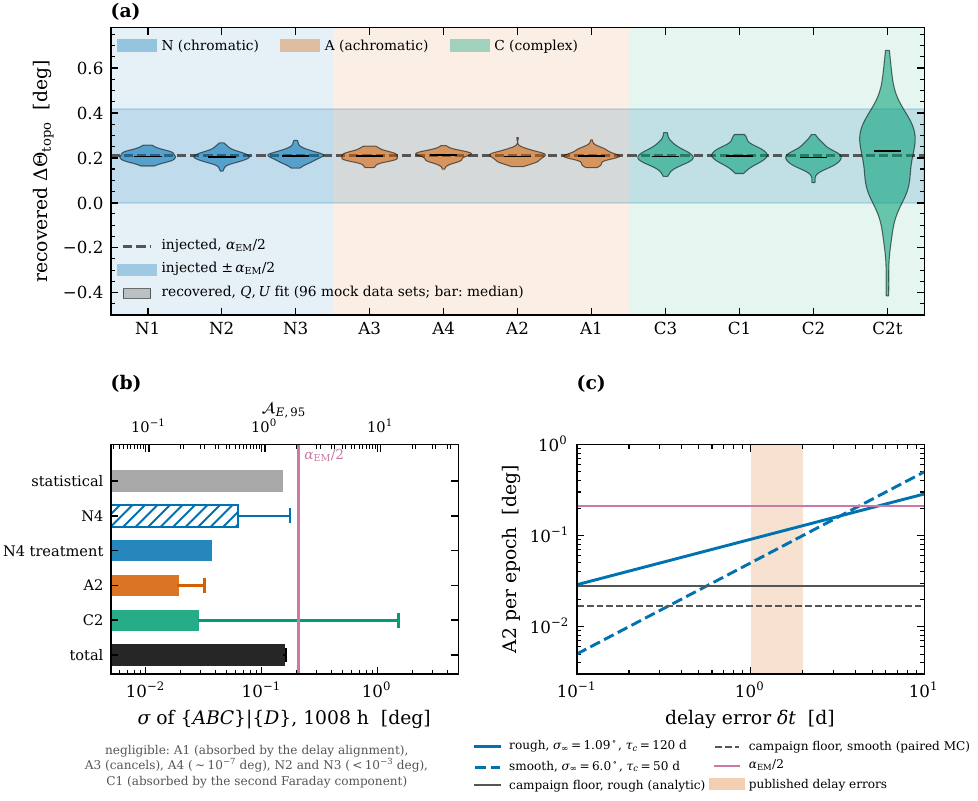}
\caption{Nuisance model of CLASS~B$1608+656$. (a) Closure test: the terms of Table~\ref{supp:tab:nuis} are switched on cumulatively in the joint $Q$, $U$ fit with $\mathcal{A}_{E} = 1$ injected on $\left\{AC\right\}|\left\{BD\right\}$ (dashed line, with the band of $\pm\alpha_{\mathrm{EM}}/2$); distribution of the recovered amplitude over $96$ simulations per step. C2 and C2t denote microlensing of an ordered and of a tangled ($p_{\mathrm{obs}}/p_{\mathrm{loc}} = 0.2$) polarized region of width $1$~pc. (b) Budget of the amplitude error of the least precise pattern, $\left\{ABC\right\}|\left\{D\right\}$, at $1008$~h on source for the ordered two-component region of width $1$~pc, each term evaluated alone; the top axis gives $\mathcal{A}_{E,95}$ of Eq.~(\ref{supp:eq:en95}). Open bars are assumed terms; the whiskers extend to the rough source benchmark (A2), to the strongly tangled region of the same width (C2) and to $\tau_{\mathrm{F}} = 0.7^{\circ}$ (N4). (c) A2 per epoch against the delay error for the two source benchmarks of Sec.~\ref{supp:sec:A}; the band is the range of the published delay errors and the markers are the campaign floor $\sigma_{\mathrm{base}}$ of Eq.~(\ref{supp:eq:base}).}
\label{supp:fig:quadladder}
\end{figure*}

\emph{Closure test.} The terms of Table~\ref{supp:tab:nuis} were switched on cumulatively in the joint fit of Sec.~\ref{supp:sec:quadmodel}, $96$ simulations per step, with $\mathcal{A}_{E} = 1$ ($0.2091^{\circ}$) injected on $\left\{AC\right\}|\left\{BD\right\}$, $24$ epochs at $45$~d, $22$ channels from $2$ to $18$~GHz and a fractional precision of $1.5\times10^{-4}$ per channel (Fig.~\ref{supp:fig:quadladder}a). The recovered amplitude remains unbiased throughout ($0.204^{\circ}$ to $0.214^{\circ}$). Its scatter is $0.021^{\circ}$ to $0.025^{\circ}$ for N1, N2, N3, A3, A4, A2 and A1, the source drift A1 being absorbed by the delay alignment; depolarization (C3) raises it to $0.038^{\circ}$ by removing signal; Faraday complexity (C1) and microlensing of an ordered polarized region of width $1$~pc (C2) add nothing measurable ($0.040^{\circ}$ and $0.039^{\circ}$), whereas microlensing of a tangled region of the same width (C2t) raises it to $0.17^{\circ}$, as its static offsets predict.

\emph{Delay errors and the A2 floor.} The delay alignment leaves A2. With the published delay errors and the smooth source benchmark of Sec.~\ref{supp:sec:A}, $1.67\%$ of null simulations exceed $3\sigma$ for a fixed pattern (against $0.27\%$ for Gaussian errors and none in $300$ with exact delays), and $8.0\%$ after the choice of the best of six patterns. A paired Monte Carlo, with identical noise and source drift and the delays either drawn from their errors or held fixed, measures the excess as a per-image static floor,
\begin{equation}
\sigma_{\mathrm{base}} = 0.0167\pm0.0011^{\circ},
\label{supp:eq:base}
\end{equation}
consistent with the A2 of Sec.~\ref{supp:sec:A} averaged over the campaign (Fig.~\ref{supp:fig:quadladder}c); it enters the static floor of every forecast below. The rough benchmark gives $0.028^{\circ}$, which raises the floor without microlensing in Table~\ref{supp:tab:reach} from $0.18$ to $0.30$ and that of the ordered 1-pc region from $0.32$ to about $0.41$, and changes the reach at $1008$~h by less than $2\%$.

\emph{Forecast.} The forecast uses thermal noise equal in flux density for every image ($3.0$~$\mu$Jy at $X$ and $Ku$ and $5.0$~$\mu$Jy at $K$ in one hour at full bandwidth), the flux densities and the polarization model of Sec.~\ref{supp:sec:quadsystem}, and the RMs of Ref.~\cite{Mitra:2012}. With a closest separation of $0.87''$, the $X$, $Ku$ and $K$ bands resolve the images in the A and B configurations of the VLA, and epochs every $45$~d that fall in those configurations number $21$ over $4.4$~yr ($12$ in A and $9$ in B). The observing budget is $T = 63\,t$ hours on source, with $t$ the hours per band per epoch; the wall-clock time adds the calibration and slewing overheads of polarimetry, which we take as $35\%$ of the on-source time. The covariance of the three contrasts is obtained from a fit of $\mathcal{M}_{2}$ to noiseless simulated data, scaled as $1/t$ and multiplied by $1.10^{2}$, a calibration against noisy Monte Carlo fits. The total covariance is Eq.~(\ref{supp:eq:Sigma}) with $\sigma_{\mathrm{static},i}^{2} = \sigma_{\mathrm{base}}^{2} + \sigma_{\mathrm{micro},i}^{2}$, where $\sigma_{\mathrm{micro},i}$ is the static microlensing offset of image $i$ (Table~\ref{supp:tab:micro}). The error of the $A$--$B$ contrast at one hour per band per epoch is $0.212^{\circ}$ where the depolarized $S$ and $C$ bands add almost nothing, and $K$ band is the most valuable addition. The forecast assumes a coherent axion background below about $0.2^{\circ}$ per image at the cadence alias which will be discussed in Sec.~\ref{supp:sec:axionbg}.

\emph{Budget.} Figure~\ref{supp:fig:quadladder}b decomposes the error of the least precise pattern, the one isolating $D$, at $1008$~h for the ordered two-component region of width $1$~pc. The statistical error dominates ($\mathcal{A}_{E,95} = 1.45$ alone) and contains the costs of N1 and C3, which the model fits; the static terms A2 and C2 together set the floor of $0.32$; an unmodeled within-epoch Faraday width of $\tau_{\mathrm{F}} = 0.25^{\circ}$ or $0.7^{\circ}$ adds $0.58$ or $1.66$ in quadrature; A1, A3, A4, C1, N2 and N3 do not contribute. Unlike the double, in which N4 dominates every epoch (Sec.~\ref{supp:sec:doublebudget}), the quad is limited by integration time down to its floor, and beyond it by the structure of the polarized region.

\begin{figure*}[t]
\centering
\includegraphics[width=0.75\textwidth]{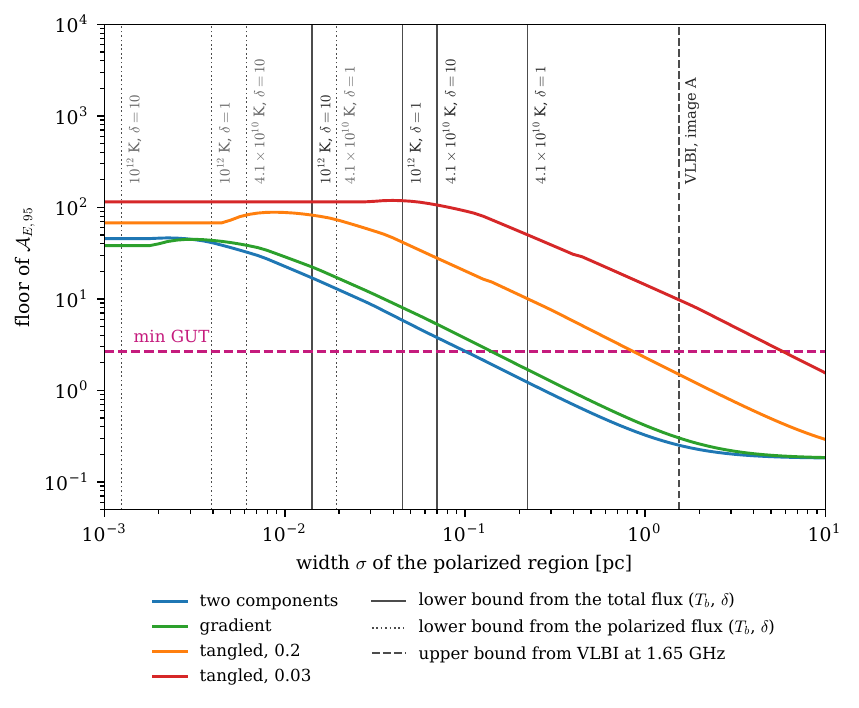}
\caption{Per-system floor of CLASS~B$1608+656$, $\mathcal{A}_{E,95}$ for infinite on-source time ($X$, $Ku$, $K$; $21$ epochs over $4.4$~yr), against the width $\sigma$ of the polarized region for the four structure families, with the size bounds of
Sec.~\ref{supp:sec:quadmicro}; every vertical line is labelled with the brightness-temperature ceiling $T_{b}$ and Doppler factor $\delta$ that it assumes. Solid: lower bounds from the total flux density of the four images, Eq.~(\ref{supp:eq:tb}), for the median core
brightness $T_{b} = 4.1\times10^{10}$~K and the inverse-Compton limit $10^{12}$~K, each with $\delta = 1$ and $10$. Dotted: the same with the polarized flux alone, which bounds only a compact polarized sub-component. Dashed: upper bound from the
VLBA images at $1.65$~GHz along the most stretched direction of the most constraining image ($A$). Horizontal dashed line: the GUT-motivated benchmark $\mathcal{A}_{E} = 8/3$.}
\label{supp:fig:quadsingle}
\end{figure*}

\emph{Reach.} Table~\ref{supp:tab:reach} gives the conditional reach $\mathcal{A}_{E,95}$ of Eq.~(\ref{supp:eq:en95}) against on-source time, its limit for infinite time (the per-system floor) and its dependence on $\tau_{\mathrm{F}}$. Fig.~\ref{supp:fig:quadsingle} gives the floor as a function of the width of the polarized region. The floor rises steeply as the region shrinks, and for the strongly tangled field it lies above the minimal GUT-motivated benchmark $\mathcal{A}_{E} = 8/3$ (min-GUT) at every width allowed by the bounds of Sec.~\ref{supp:sec:quadmicro}. Figure~\ref{fig:single} of the Letter gives the detection efficiency at the post-search operating point of Sec.~\ref{supp:sec:radiation}: at $1008$~h it reaches $0.5$ at $\mathcal{A}_{E,50} = 1.08$, $1.18$, $4.61$, $4.04$ and $23.3$ for the five rows of Table~\ref{supp:tab:reach}, and at $1.70$ and $3.35$ for the ordered 1-pc region with $\tau_{\mathrm{F}} = 0.25^{\circ}$ and $0.7^{\circ}$. $\mathcal{A}_{E,50}$ averages over patterns with the Crofton shares at the searched threshold, whereas $\mathcal{A}_{E,95}$ is set by the least precise pattern at $1.96$ standard errors, so the two differ in either direction. For the ordered 1-pc region a string with $\mathcal{A}_{E} = 8/3$ is detected with probability $0.5$ from $T\approx149$~h. Identifying its pattern as well requires $\mathcal{A}_{E} = 1.33$ at $1008$~h, because the pattern isolating the faint image $D$, which carries $26\%$ of the Crofton measure [Eq.~(\ref{supp:eq:shares})], has the largest error. The reach of this system is set by what is not known about its polarized emission rather than by integration time.

\begin{table*}[t]
\caption{Conditional reach $\mathcal{A}_{E,95}$ of CLASS~B$1608+656$, given one threading string, for $X$, $Ku$ and $K$ over $4.4$~yr at $T = 252$, $1008$ and $4032$~h on source and in the limit of infinite time (the per-system floor); two-deflector macro-model, $f_{\star} = 0.2$, $M = 0.3\,M_{\odot}$, $600$~km\,s$^{-1}$, static floor of Eq.~(\ref{supp:eq:base}). The last two columns add a within-epoch Faraday width $\tau_{\mathrm{F}}$ at $1008$~h. Widths $\sigma$ are per-axis Gaussian widths.}
\label{supp:tab:reach}
\renewcommand{\arraystretch}{1.15}
\begin{ruledtabular}
\begin{tabular}{lcccccc}
Polarized region & $252$~h & $1008$~h & $4032$~h & floor & $\tau_{\mathrm{F}} = 0.25^{\circ}$ & $\tau_{\mathrm{F}} = 0.7^{\circ}$ \\
\hline
no microlensing & $2.89$ & $1.46$ & $0.75$ & $0.18$ & $1.57$ & $2.21$ \\
(a) two components, $\sigma = 1$~pc & $2.91$ & $1.48$ & $0.79$ & $0.32$ & $1.60$ & $2.22$ \\
(a) two components, $\sigma = 0.1$~pc & $3.95$ & $3.05$ & $2.78$ & $2.68$ & $3.11$ & $3.47$ \\
(c) tangled, $0.2$, $\sigma = 1$~pc & $3.70$ & $2.71$ & $2.40$ & $2.29$ & $2.78$ & $3.18$ \\
(d) tangled, $0.03$, $\sigma = 1$~pc & $14.6$ & $14.4$ & $14.3$ & $14.3$ & $14.4$ & $14.5$ \\
\end{tabular}
\end{ruledtabular}
\end{table*}

\subsection{Coherent axion background}
\label{supp:sec:axionbg}
Before we move onto the quad surveys and applying the nuisance ladder for a population, it is instructive to consider the case of oscillatory backgrounds of axion dark matter which constitute additional achromaticity. If an ultralight axion-like field makes up the dark matter, it oscillates as $a = a_{0}\cos\left(m_{a}t + \varphi\right)$, with observed period $P = 1.31\left(1+z_{s}\right)\left(10^{-22}~\mathrm{eV}/m_{a}\right)$~yr for a source at redshift $z_{s}$. The rotation of an image is $g_{a\gamma}/2$ times the field at absorption minus the field at emission~\cite{Fedderke:2019ajk,Agrawal:2019lkr}. The observer term is common to all images at one observing time and cancels in every contrast, so the contrast of images $i$ and $j$ samples the field at the source at emission times separated by their delay~\cite{Basu:2021}:
\begin{equation}
\begin{split}
\Delta\Theta_{ij}^{\mathrm{bg}}(t) &= \vartheta_{a}\left[\cos\left(\frac{2\pi\left(t-\Delta t_{i}\right)}{P} + \varphi\right) - \cos\left(\frac{2\pi\left(t-\Delta t_{j}\right)}{P} + \varphi\right)\right]\\
&= 2\vartheta_{a}\sin\left(\frac{\pi\Delta t_{ij}}{P}\right)\sin\left(\frac{2\pi\left(t-\overline{\Delta t}_{ij}\right)}{P} + \varphi\right),
\qquad \vartheta_{a} \equiv \frac{g_{a\gamma}\,a_{0,s}}{2},
\end{split}
\label{supp:eq:axionbg}
\end{equation}
with $t$ the observing time, $\Delta t_{i}$ the delay of image $i$, $\Delta t_{ij} = \Delta t_{i} - \Delta t_{j}$, $\overline{\Delta t}_{ij} = \left(\Delta t_{i} + \Delta t_{j}\right)/2$ and $a_{0,s}$ the amplitude of the field at the source, set by the unknown dark-matter density there. The angle $\vartheta_{a}$ is the amplitude of the rotation at the source. This is the shared-source phase model: all contrasts carry the same $\vartheta_{a}$ and $\varphi$, each is suppressed by $2\sin\left(\pi\Delta t_{ij}/P\right)$, and at one observing time each is shifted in phase by $2\pi\overline{\Delta t}_{ij}/P$. For CLASS~B$1608+656$ the delays relative to $B$ are $31.5$, $36.0$ and $77.0$~d for $A$, $C$ and $D$ (Sec.~\ref{supp:sec:quadsystem}), so the midpoints are $15.75$, $18.0$ and $38.5$~d.

\begin{figure*}[t]
\centering
\includegraphics[width=\textwidth]{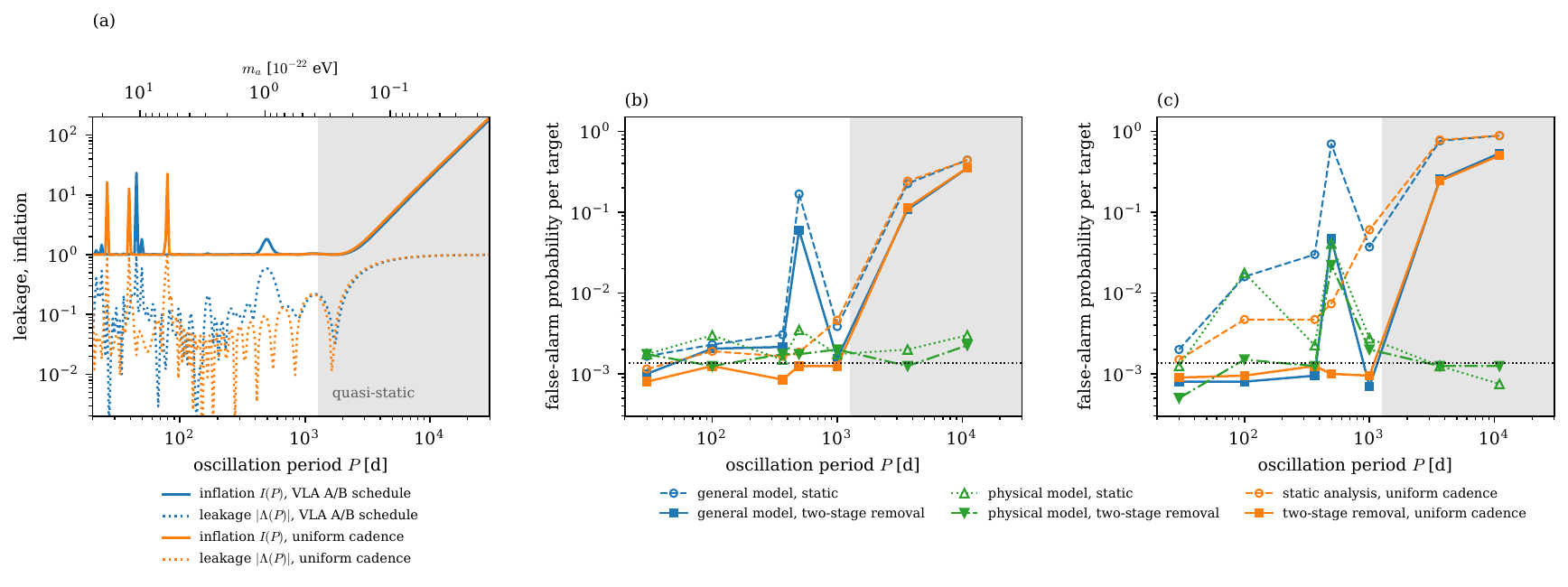}
\caption{Coherent axion background in CLASS~B$1608+656$, $1008$~h on source. (a) Leakage $\Lambda(P)$ of a unit oscillation into the weighted epoch mean, Eq.~(\ref{supp:eq:leak}) (dotted), and inflation $\mathcal{I}(P)$ of the error of the static amplitude when the sinusoid is fitted, averaged over patterns with the Crofton shares (solid), for the schedule of the A and B configurations and for a uniform cadence; the top axis gives $m_{a}$ and the shaded region is the quasi-static regime. (b), (c) False-alarm probability per target without a string in the general model, Eq.~(\ref{supp:eq:axionbggen}), for $\vartheta_{\mathrm{osc}} = 0.2^{\circ}$ and $0.5^{\circ}$, for the static analysis and the two-stage removal on both schedules; the dotted line marks $1.35\times10^{-3}$.}
\label{supp:fig:axionbg}
\end{figure*}

Two models of the background were simulated on the schedule of Sec.~\ref{supp:sec:quadsingle} ($21$ epochs in the A and B configurations, $1008$~h on source). In the \emph{physical model}, Eq.~(\ref{supp:eq:axionbg}), image $i$ receives $\Theta_{i}^{\mathrm{bg}}(t) = \vartheta_{a}\cos\left[2\pi\left(t - \Delta t_{i}\right)/P + \varphi\right]$, with one amplitude $\vartheta_{a}$, drawn from a Rayleigh distribution of rms $\vartheta_{\mathrm{osc}}$, and one uniform phase $\varphi$ per target. The \emph{general model} draws an amplitude and a phase for every image independently,
\begin{equation}
\Theta_{i}^{\mathrm{bg}}(t) = \vartheta_{i}\cos\left(\frac{2\pi t}{P} + \varphi_{i}\right),\qquad \left\langle\vartheta_{i}^{2}\right\rangle^{1/2} = \vartheta_{\mathrm{osc}},\qquad \varphi_{i}\ \text{uniform on}\ \left[0, 2\pi\right);
\label{supp:eq:axionbggen}
\end{equation}
the physical model is the particular correlation $\vartheta_{i} = \vartheta_{a}$, $\varphi_{i} = \varphi - 2\pi\Delta t_{i}/P$, not a sub-ensemble of Eq.~(\ref{supp:eq:axionbggen}). Both are scored with the static test of Sec.~\ref{supp:sec:quadmodel} at its nominal threshold ($1.35\times10^{-3}$; $4000$ simulations per cell, Monte Carlo error $0.0006$) and with a two-stage removal. The first stage fits the contrast of each image $i$ with $B$ at the epochs $t_{e}$ with a free mean and a sinusoid,
\begin{equation}
d_{i,e} = \bar{d}_{i} + \varrho_{i}\cos\left(\omega t_{e} + \psi_{i}\right),
\label{supp:eq:twostage}
\end{equation}
and selects the trial frequency $\hat{\omega}$ that most improves the fit summed over the contrasts, so that a static pattern, which the means absorb, cannot select it. The second evaluates the pattern statistic on the means $\bar{d}_{i}$ with the sinusoids at $\hat{\omega}$ projected out. How strongly an oscillation leaks into the static analysis is set by the schedule: with epoch weights $a_{e}$ summing to one, a unit oscillation leaves in the weighted mean of the epochs an offset of modulus at most
\begin{equation}
\Lambda(P) = \left|\sum_{e}a_{e}\,e^{2\pi i t_{e}/P}\right| ,
\label{supp:eq:leak}
\end{equation}
and fitting the sinusoid inflates the error of the static amplitude by a factor $\mathcal{I}(P)$, averaged over patterns with the Crofton shares (Fig.~\ref{supp:fig:axionbg}a).

For the general model and periods of $30$ to $1000$~d away from the cadence alias, the static false-alarm probability is between $0.0016$ and $0.0038$ at $\vartheta_{\mathrm{osc}} = 0.2^{\circ}$; and between $0.016$ and $0.037$ at $0.5^{\circ}$. The removal brings it to between $0.0006$ and $0.0022$ for $\vartheta_{\mathrm{osc}}\le0.5^{\circ}$ at a cost of $0.05$ to $0.08$ in detection efficiency (Fig.~\ref{supp:fig:axionbg}b, c). For the physical model, the static false-alarm probability is at most that of the general model in every cell (largest excess $0.7\sigma$), because every contrast is suppressed by $2\sin\left(\pi\Delta t_{ij}/P\right)$: away from the alias it stays at or below $0.0030$ for $\vartheta_{\mathrm{osc}}\le0.2^{\circ}$, and in the quasi-static regime ($P = 10$ and $30$~yr) at or below $0.0030$ up to $1^{\circ}$, against $0.22$ to $0.98$ for the general model. Two regimes remain.

\emph{Cadence alias.} In the simulated schedule the VLA returns to the same configuration every $495$~d, eleven steps of the $45$-d cadence, so the epochs of each configuration fall at nearly the same phase of an oscillation of that period ($m_{a}\approx2.3\times10^{-22}$~eV), which then acts as an offset that differs between the A and B epochs but is constant within each. Near $495$~d an offset pattern cannot be distinguished from an oscillation by these data. For the general model, the removal lowers the false-alarm probability from $0.17$ to $0.06$ at $\vartheta_{\mathrm{osc}} = 0.2^{\circ}$ and from $0.70$ to $0.047$ at $0.5^{\circ}$, not to the nominal value. For the physical model the static false-alarm probability at the alias is $0.0035$, $0.041$ and $0.23$ at $0.2^{\circ}$, $0.5^{\circ}$ and $1^{\circ}$, and after the removal $0.022$ and $0.071$ at $0.5^{\circ}$ and $1^{\circ}$, the latter above the general model ($0.010$). A uniform cadence over the same span removes the alias: with the removal the false-alarm probability is $0.0005$ to $0.0016$ at every period from $30$ to $1000$~d and every amplitude up to $1^{\circ}$.

\emph{Quasi-static regime.} For $P$ longer than the campaign, the oscillation is a slowly drifting offset. In the physical model its contrasts with $B$ are proportional to the delays, in the ratio $0.41:0.47:1$ for $A$, $C$ and $D$, and suppressed by $2\pi\Delta t_{ij}/P$ ($0.13$ for $D$ at $P = 10$~yr), which keeps its false-alarm probability low. In the general model the offsets of the images are independent, and the false-alarm probability at $0.2^{\circ}$ and $P = 10$~yr is $0.11$. A delay-proportional pattern is not quantized, but whether the quantization test rejects it depends on the noise at the level of the offset of $D$, and we do not claim that it does. In a survey, such offsets are independent between targets and enter the residual width $\sigma_{a}$ of the population likelihood, whereas within one target the physical model correlates them in the ratio of the delays, which the Gaussian model of $\sigma_{a}$ does not describe.

The forecasts of Secs.~\ref{supp:sec:quadsingle} and \ref{supp:sec:quadsurvey} therefore assume a coherent background below about $0.2^{\circ}$ per image at the alias period and, for backgrounds outside Eq.~(\ref{supp:eq:axionbg}) such as the general model, also in the quasi-static regime and for larger backgrounds they are optimistic.

\subsection{Quad surveys}
\label{supp:sec:quadsurvey}

Alone, B$1608+656$ is threaded with probability $3\times10^{-4}$ at $\xi = 100$, so an unconditional statement is a property of a sample. We consider populations of quads that share the error model of B$1608+656$ (Sec.~\ref{supp:sec:quadsingle}) and the geometry of a cross quad of largest separation $1.2''$, for which Eqs.~(\ref{supp:eq:pright}) and (\ref{supp:eq:betaeff}) give $\beta_{\mathrm{eff}} = 1.697''$ and $p(\xi) = 1.697\times10^{-6}\,\xi$, with an ordered polarized region of width $1$~pc. These B1608-like populations are assumed benchmarks: no such samples exist, and the per-target error model is that of the one quad for which a forecast can be built. The targets are not identical: each survey contains three classes of equal size whose effective integration is $0.5$, $1$ and $1.5$ times the nominal, representing a spread of polarized flux density. Four designs are compared: three that share a total of $10^{5}$~h on source ($100$ targets at $1008$~h, $400$ at $252$~h and $1600$ at $63$~h, i.e.\ $16$, $4$ and $1$~h per band per epoch) and a deep reference of $1500$ targets at $1008$~h ($1.51\times10^{6}$~h), which shows what the method delivers per unit of data rather than a feasible program. With $35\%$ overhead, the wall-clock times are around $1.4\times10^{5}$ for the first three designs and $2.0\times10^{6}$~h for the last design.

\begin{figure*}[t]
\centering
\includegraphics[width=\textwidth]{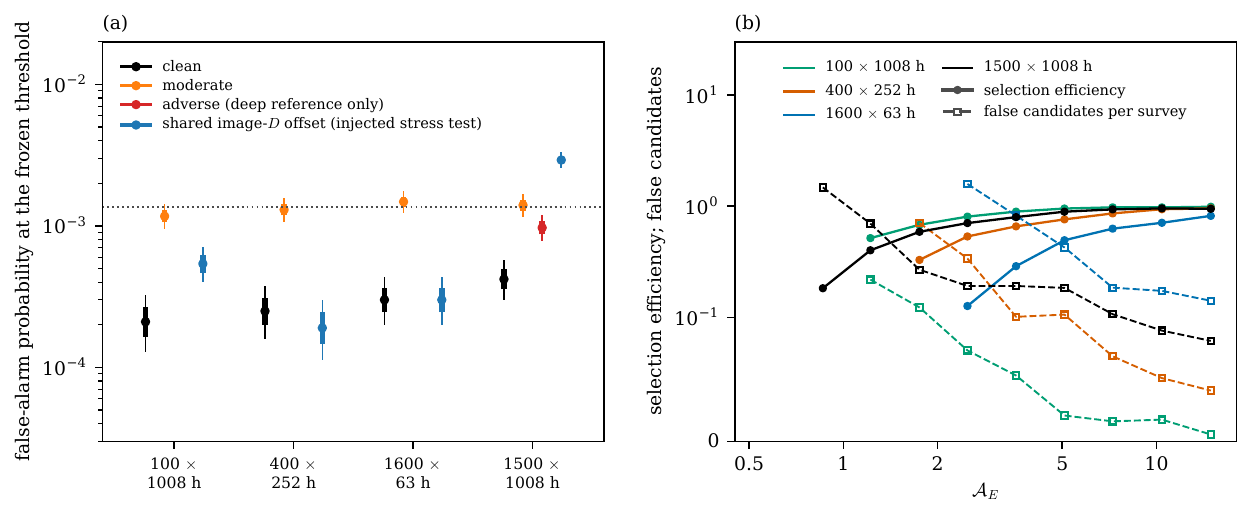}
\caption{Quad surveys at the global operating point (false-alarm probability $1.35\times10^{-3}$ after the search over $\mathcal{A}_{E}$ and $\xi$); the $50\%$-power contours are Fig.~\ref{fig:survey} of the Letter. (a) False-alarm probability delivered by the frozen threshold in the independent validation bank, for each design and for
the clean and moderate nuisance populations, the adverse population (deep reference only) and the injected stress test with an offset of image $D$ common to all targets, with Clopper--Pearson $68\%$ (thick) and $95\%$ (thin) intervals; open markers have no exceedance; the dotted line is the nominal $1.35\times10^{-3}$. (b) Selection efficiency of threaded targets and expected number of false candidates per survey against
$\mathcal{A}_{E}$ at the density where $P_{\mathrm{det}} = 0.5$, clean population.}
\label{supp:fig:population}
\end{figure*}

\emph{Operating point.} The discovery statistic $T_{0}$ of Eq.~(\ref{supp:eq:T0}) is calibrated on string-free surveys for three nuisance populations $\eta = \left(\sigma_{a}, f_{\mathrm{out}}\right)$: clean $\left(0, 10^{-3}\right)$, moderate $\left(0.05^{\circ}, 10^{-2}\right)$ and, for the deep reference, adverse $\left(0.10^{\circ}, 5\times10^{-2}\right)$. A calibration bank of $7.5\times10^{4}$ surveys per population sets the threshold as the largest, over the populations, of the empirical $\left(1 - 1.35\times10^{-3}\right)$ quantile, which about $100$ surveys exceed, so that the false-alarm probability it implies is known to $10\%$: $T_{0}\ge7.71$, $9.30$, $10.27$ and $10.62$ for $N = 100$, $400$, $1600$ and the deep reference. The threshold is then frozen, and an independent validation bank of $10^{5}$ surveys per population, $135$ expected exceedances at the nominal rate, measures the false-alarm probability that it delivers, with Clopper--Pearson intervals (Fig.~\ref{supp:fig:population}a). The moderate population gives $\left(1.17\text{--}1.48\right)\times10^{-3}$ across the four designs ($1.40\times10^{-3}$ for the deep reference). The clean and adverse populations lie below the nominal rate ($0.42\times10^{-3}$ and $0.97\times10^{-3}$ for the deep reference), because the threshold is the largest over the populations. A shared-calibration control, in which every target of a survey carries the same achromatic offset of image $D$, drawn per survey from a Gaussian of rms $0.05^{\circ}$, represents an instrumental offset common to all targets (Sec.~\ref{supp:sec:A}), which the per-image residual does not describe. It gives $0.54$, $0.19$ and $0.30\times10^{-3}$ for $N = 100$, $400$ and $1600$, but $2.92\times10^{-3}$ for the deep reference ($95\%$ interval $2.60$--$3.27\times10^{-3}$), a factor $2.2$ above the nominal rate: a common offset adds coherently over the survey, most in the design with the most targets at the greatest depth. The deep threshold therefore holds only if offsets shared by all targets are calibrated to well below $0.05^{\circ}$ or included in the model of the residuals.

\emph{Detection power.} Given $N_{t}$ threaded quads, the data of a survey do not depend on $\xi$. Surveys were therefore simulated with exactly $N_{t}$ threaded quads at fixed $\mathcal{A}_{E}$, for twelve values of $N_{t}$ from $1$ to $100$ and ten values of $\mathcal{A}_{E}$ from $0.6$ to $14.9$, and the probability $P_{N_{t}}\left(\mathcal{A}_{E}\right)$ that $T_{0}$ exceeds the frozen threshold was recorded. The detection power at any density follows as
\begin{equation}
P_{\mathrm{det}}\left(\mathcal{A}_{E}, \xi\right) = \sum_{N_{t}}\mathrm{Bin}\left(N_{t}\,|\,N, p(\xi)\right)P_{N_{t}}\left(\mathcal{A}_{E}\right),
\label{supp:eq:power}
\end{equation}
on a continuous grid in $\xi$. Its Monte Carlo uncertainty follows from a parametric bootstrap that redraws every $P_{N_{t}}$ from its binomial distribution ($400$ replicas, $16$--$84\%$ intervals). The density $\xi_{50}$ at which $P_{\mathrm{det}} = 0.5$ is, for $\mathcal{A}_{E} = 2.49$ and $7.24$ in units of $10^{3}$: $1.1$ and $0.71$ for the deep reference, $13$ and $9.1$ for $100\times1008$~h, $7.7$ and $3.0$ for $400\times252$~h, and $14$ and $1.5$ for $1600\times63$~h, with bootstrap intervals within $3\%$ of these values (Fig.~\ref{fig:survey} of the Letter). The moderate population raises $\xi_{50}$ of the deep reference at $\mathcal{A}_{E} = 3.56$ from $843$ to $988$. At a fixed $10^{5}$~h the allocation that reaches the lowest density is $400$ targets at $4$~h per band per epoch for $\mathcal{A}_{E} = 2.49$, and $1600$ targets at $1$~h for $\mathcal{A}_{E} = 3.56$ and $7.24$: deep observations of fewer targets win when the quantum is small, because a threaded target must first be detected, and many shallow targets win when it is large, because the number of threaded targets then limits the power. Figure~\ref{supp:fig:population}b gives the selection efficiency of threaded targets and the expected number of false candidates (Sec.~\ref{supp:sec:poplike}) at $\xi_{50}$.

\emph{Exclusion.} Near the boundary $\xi\to0$ the statistic $t$ of Eq.~(\ref{supp:eq:tFC}) does not follow its asymptotic law, so its $95\%$ critical values were obtained from simulated surveys at each tested point for the deep reference with identical targets. They range from $4.8$ to $6.3$, and with them the coverage on independent surveys is $0.90$ to $0.97$ ($0.94$ on average), consistent with $0.95$ within the Monte Carlo error of $0.02$ while the asymptotic value $5.99$, gives $0.90$ to $0.98$.

Every design inherits the per-target error model of B$1608+656$ and therefore its two unmeasured inputs, the polarization of the faintest image and the size and order of the polarized region. Section~\ref{supp:sec:followup} lists, for each candidate quad, the observations that would replace these assumptions by measurements.

\clearpage
\section{Follow-up observations for candidate quads}
\label{supp:sec:followup}

Table~\ref{supp:tab:followup} summarizes the polarimetry, delays,
and follow-up needs of the candidate quads. Only CLASS~B$1608+656$ has the
observational inputs for the forecast in Sec.~\ref{supp:sec:quadsingle}.

\begin{table*}[!htbp]
\caption{Published polarimetry and time delays of the candidate quads, the factor that limits each system and the observation that removes it. Fractions are of the total intensity of the image named; RMs in rad\,m$^{-2}$.}
\label{supp:tab:followup}
\renewcommand{\arraystretch}{1.2}
\begin{ruledtabular}
\begin{tabular}{>{\raggedright\arraybackslash}p{2.0cm}>{\raggedright\arraybackslash}p{4.4cm}>{\raggedright\arraybackslash}p{3.2cm}>{\raggedright\arraybackslash}p{2.8cm}>{\raggedright\arraybackslash}p{3.3cm}}
Candidate & Published polarimetry & Time delays & Main limitation & Required observation \\
\hline
CLASS B$1608+656$ & one VLA epoch at $4.9$--$22.5$~GHz: $A$, $B$, $C$ at $0.6$--$1.1\%$ ($\pm0.3$--$0.5\%$), $D$ unconstrained; RMs from three methods disagree by up to $10^{4}$~rad\,m$^{-2}$~\cite{Mitra:2012} & measured, errors $1$--$2$~d~\cite{Fassnacht:2002} & polarized fraction of $D$; size and order of the polarized region & resolved multi-session polarimetry at $X$, $Ku$, $K$ with leakage calibration at the $0.1\%$ level; polarization VLBI at $15$--$22$~GHz; polarimetric monitoring of the drift \\
\hline
JVAS B1422$+$231 & $A$, $B$, $C$ about $1.5\%$ and $D$ $1.7\pm0.1\%$ at $8.4$~GHz; RMs $-418\pm20$, $-371\pm70$, $-352\pm72$ for $A$, $B$, $C$, that of $D$ unconstrained~\cite{Biggs:2023} & predicted $\lesssim1$~d between the bright images and about a week for $D$; not constrained by VLA monitoring~\cite{Patnaik:2001,Biggs:2023} & delays against a source angle that rotated by about $60^{\circ}$ in $6.5$ months~\cite{Biggs:2023}; extrinsic variability & high-cadence full-Stokes monitoring to measure the delays from the angle curves; wideband polarimetry of $D$ \\
\hline
MG J0414$+$0534 & $15$~GHz: $A1$ $1.26\pm0.11\%$, $A2$ $1.23\pm0.09\%$, at the level where the calibration was uncertain~\cite{Katz:1997}; at $15$~GHz also $0.26\pm0.26\%$ and $0.30\pm0.15\%$, and $B$ $0.35\pm0.11\%$ at $8.4$~GHz, $C$ unconstrained; RMs $47\pm30$, $68\pm44$, $26\pm81$, $-266\pm241$~\cite{Mitra:2012} & not measured & polarized fraction unestablished, $\lesssim1\%$; no delays & deep A-configuration polarimetry at $X$, $Ku$, $K$; a bound on the drift of the source angle \\
\hline
CLASS B1933$+$503 & none reported for the four core images ($3.3$--$15.7$~mJy at $8.4$~GHz)~\cite{Sykes:1998,Biggs:2000} & unmeasured & no polarimetry; delays unmeasured & first polarimetry of the core images; then a drift bound \\
\hline
CLASS B2045$+$265 & VLA $8.5$~GHz: no polarized emission above $0.34\%$ of the peak (image $A$)~\cite{Fassnacht:1999}. Stacked VLA $12$--$18$~GHz: $|Q|,|U|<13~\mu$Jy ($5\sigma$ per Stokes component)~\cite{Lentz:2024} & predicted $\lesssim8$~h among $A$, $B$, $C$ and about $142\,h^{-1}$~d to $D$; not measured~\cite{Fassnacht:1999} & no polarization detected; $D$ is $0.47$~mJy at $15$~GHz~\cite{Lentz:2024} & low priority at the sensitivity assumed here \\
\hline
CLASS B0712$+$472 & MERLIN $5$~GHz: no polarization above $2\sigma$, $1\%$ of the flux of $A$ (upper limit)~\cite{Jackson:1998} & not measured; predicted $9$ and $20$~d~\cite{Rumbaugh:2015} & $A$ and $B$ $0.17''$ apart; $D$ at $0.9$--$1.1$~mJy~\cite{Jackson:1998} & polarimetry at $K$ in A configuration or with the VLBA; monitoring that resolves $A$ from $B$ \\
\end{tabular}
\end{ruledtabular}
\end{table*}

For B$1608+656$, image $D$ limits the reach. In the ordered 1-pc
model at $300$~h on source, increasing its assumed $p_{\max}$ from
$0.5\%$ to $4\%$ lowers the forecast $\mathcal{A}_{E,95}$ from
$10.8$ to $1.4$. Using either alternative set of fiducial RMs
from Ref.~\cite{Mitra:2012} changes the reach by about $3\%$.
An $18$-h observation divided equally among $X$, $Ku$, and $K$ reaches
thermal errors of $0.01$--$0.02$ and $0.03$--$0.05$ percentage points
per band for the polarized fractions of $B$ and $D$, respectively.
For a small instrumental leakage fraction $\epsilon_{\mathrm{leak}}$,
the maximum angle bias is $\epsilon_{\mathrm{leak}}/(2p_i)$ in radians.
At $\epsilon_{\mathrm{leak}}=0.1\%$ this is $1.4^{\circ}$ to $2.4^{\circ}$
per band and epoch for $D$ before averaging
\cite{NRAO:VLApol,NRAO:VLAcal}. Polarization VLBI would constrain the source
structure that sets the floors in Table~\ref{supp:tab:reach}.

For B2045$+$265, even an optimistic polarized flux of $13~\mu$Jy for
image $D$ would require about $10^3$~h in $Ku$ to measure its angle to
the $0.209^{\circ}$ scale for $|\mathcal{A}_E|=1$, using the thermal
noise in Sec.~\ref{supp:sec:quadsingle} and the required polarized
signal-to-noise ratio $1/(2q)\simeq137$ with $q$ in radians
\cite{Lentz:2024}. This exposure is for one image and one band.

\end{document}